\documentclass[journal]{IEEEtran}

\usepackage{amsmath}
\usepackage{amssymb}
\usepackage{bm}
\usepackage{graphicx}
\usepackage{cite}
\usepackage{url}
\usepackage{booktabs}
\usepackage{multirow}
\usepackage{subcaption}
\usepackage{xcolor}
\usepackage{hyperref}
\usepackage{listings}

\title{
Real-Time Controller-Decoder Demonstration for Early Logical Non-Clifford Circuits}

\author{ Yaniv~Kurman, Tom~Dvir, Avishai~Ziv, Ethan~Baratz, Dean~Poulos, Lorenzo~Leandro, Yoav~Romach, and Yonatan~Cohen \\
\small Quantum Machines Inc.
\thanks{ Corresponding author: Yaniv Kurman (e-mail: yanivk@quantum-machines.co). } }

\begin{document}

\maketitle

% \IEEEpubid{\begin{minipage}{\textwidth}\ \\[40pt]
% \footnotesize
% Date of publication xxxx 00, 0000, date of current version xxxx 00, 0000.\\
% \textit{Digital Object Identifier 10.1109/TQE.2026.XXXXXXX}\\[4pt]
% This work is licensed under a Creative Commons Attribution 4.0 License. For more information, see \url{http://creativecommons.org/licenses/by/4.0/}
% \end{minipage}}

\begin{abstract}
    Executing non-Clifford logical circuits under quantum error correction (QEC) requires real-time control logic and controller-decoder coordination.
    In particular, magic-state preparation relies on heralded protocols with real-time decision making, and non-Clifford logic requires decoding-dependent pulse modification.
    Here, we show how an integrated controller-decoder system orchestrates these operations within a unified execution framework.
    As a representative workload, we implement logical iterative quantum phase estimation (QPE) on a distance-3 surface code, where each shot performs heralded abort-and-retry state preparation and decoding-dependent feed-forward, with gate parameters updated from decoded logical outcomes within the same execution flow.
    Although no physical qubits are used, the system executes the full control and decoding workload exactly as it would with quantum hardware, here driven by pre-generated measurement data.
    Using a CPU-based minimum-weight perfect matching (MWPM) decoder, we measure latencies below $3.2~\mu\mathrm{s}$ and $2.84~\mu\mathrm{s}$ for $90\%$ and $75\%$ of shots, respectively, at a physical error rate of $0.3\%$, including decoding, bidirectional communication, and feed-forward processing.
    To further reduce this latency, we implement a real-time decoder-selection scheme that dynamically selects between an embedded decoder inside the controller's Pulse Processing Unit (PPU) and the CPU decoder, based on the circuit's measurements.
    The embedded decoder is used when all ancillary qubits are measured in the $|0\rangle$ state, achieving a deterministic decoding latency of $236~\mathrm{ns}$ and reducing the average decoding latency to $349~\mathrm{ns}$ ($558~\mathrm{ns}$) at physical error rates of $0.1\%$ ($0.3\%$).
    These results demonstrate a controller-decoder orchestration framework for non-Clifford logical circuits that is independent of the error-correcting code, decoder implementation, and qubit modality.
    Moreover, this ``qubitless'' setup enables systematic exploration of the scaling, performance, and architecture of the classical hardware required for fault-tolerant quantum computing.
\end{abstract}


\section{Introduction}
\label{sec:introduction}

Quantum error correction (QEC) is currently the only known path toward utility-scale quantum computation due to its ability to exponentially reduce quantum errors when increasing code distance.
Below a code- and decoder-dependent threshold error rate $p_{\mathrm{th}}$, the logical error rate of a distance-$d$ code is suppressed as $(p_{\mathrm{phys}}/p_{\mathrm{th}})^{(d-1)/2}$, where $p_{\mathrm{phys}}$ is the physical error rate~\cite{AharonovBenOr2008,Dennis2002,Fowler2012,Terhal2015}.
Over the past several years, superconducting~\cite{Krinner2022,Zhao2022,GoogleQAI2023,GoogleQAI2025}, trapped-ion~\cite{daSilva2024,Erhard2021,RyanAnderson2024,Lavasani2026}, and neutral-atom~\cite{Reichardt2024,Bluvstein2025} platforms have demonstrated increasingly convincing evidence of this promise, including below-threshold scaling with code distance~\cite{GoogleQAI2025,Bluvstein2025} and fault-tolerant logical operations~\cite{Erhard2021,RyanAnderson2024,Lacroix2025,Lin2026}.
In nearly all of these demonstrations, however, the implemented logical circuits were Clifford circuits, where the sequence of physical operations is predetermined and decoding can be completed in post-processing~\cite{Knill2005,Terhal2015,Lin2026}.
While such demonstrations establish key ingredients of fault tolerance, Clifford circuits can be efficiently simulated classically and therefore are insufficient for reaching quantum advantage~\cite{Gottesman1998,Aaronson2004}.

Universal quantum computation with QEC requires non-Clifford logical gates, such as the $T$ gate or arbitrary-angle rotations~\cite{BravyiKitaev2005}.
Implementing these logical gates introduces real-time classical control requirements that couple the quantum processor, controller, and decoder during circuit execution~\cite{Terhal2015,kurman2026shor}.
Two such requirements are particularly important.
The first is real-time decision making on heralding measurements during the preparation of high-fidelity magic states, through protocols such as injection~\cite{Li2015,gidney2023hook} or cultivation~\cite{GidneyShuttyJones2024}, to avoid post-selection that exponentially grows experiment time with the number of gates.
Such heralded protocols include abort-and-retry, in which a failed preparation is discarded and immediately restarted, and repeat-until-success (RUS) in its narrow sense, in which a failure outcome is followed by an outcome-dependent recovery circuit~\cite{PaetznickSvore2014,Brown2023, Akahoshi2024}.
The second requirement is decoding-dependent feed-forward, needed to complete the fault-tolerant implementation of logical non-Clifford gates~\cite{GottesmanChuang1999,Fowler2012,Litinski2019,Akahoshi2024}.
Together, these operations create closed-loop interactions in which measurement outcomes must be processed and acted upon during QEC circuit execution.

\begin{figure*}[t]
    \centering
    \includegraphics[width=\textwidth]{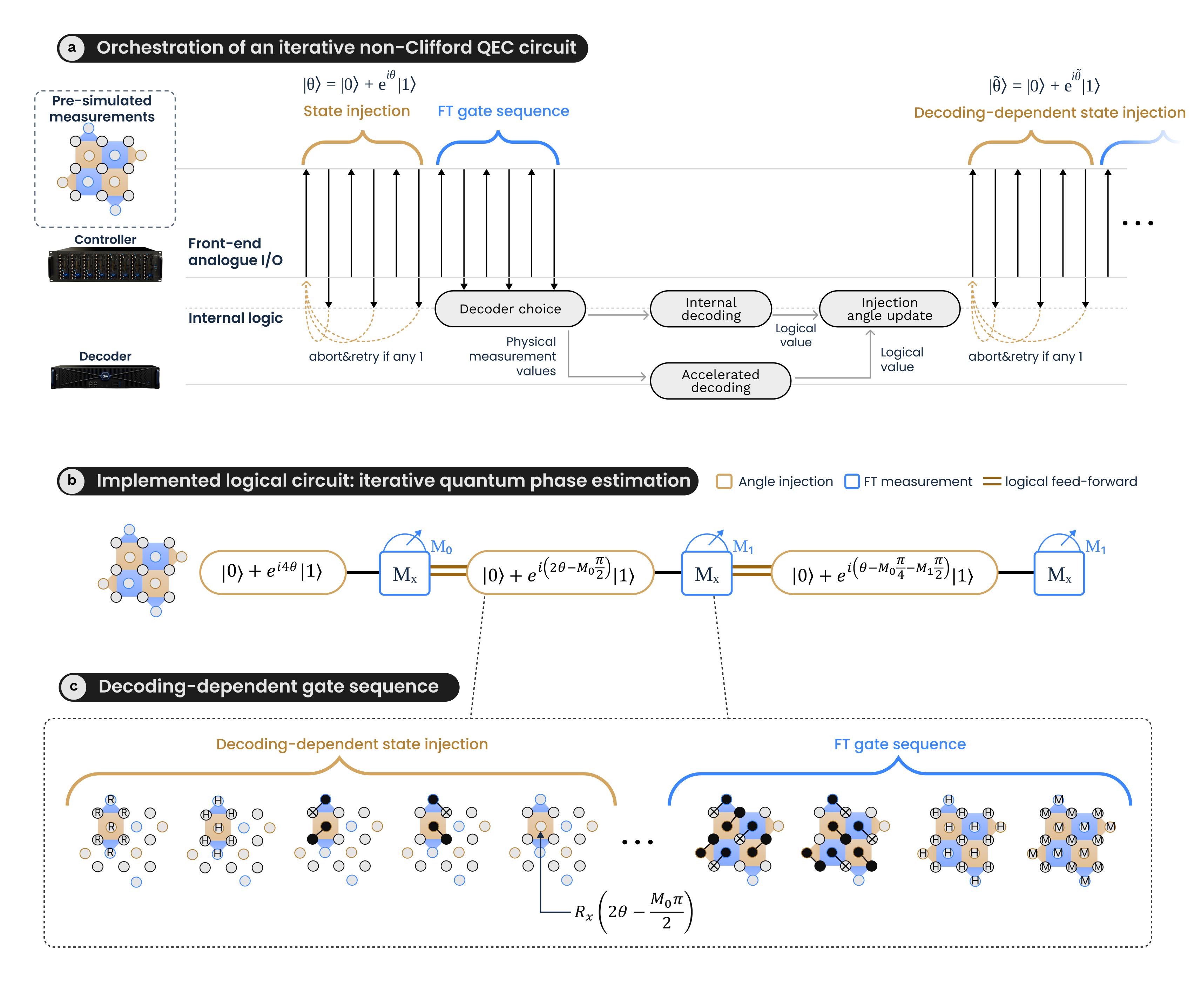}
    \caption{
    Overview of the demonstrated workload.
    (a) Experimental setup. A quantum controller executes a fault-tolerant (FT) non-Clifford logical circuit, comprising a state injection protocol followed by an FT measurement, and is supplied with pre-generated measurement records representative of a distance-3 surface-code processor under a realistic noise model.  
    In real time, the controller's logic determines whether to use an internal or external decoder, the latter a CPU-based decoder linked via a low-latency connection. 
    The decoded logical value is returned and conditions subsequent execution.
    (b) Iterative quantum phase estimation circuit estimating angle $\theta$. The algorithm comprises $N=3$ subcircuits connected via logical feed-forward (mustard).
    Each subcircuit contains an angle-injection stage (gold) followed by a fault-tolerant logical measurement (blue). 
    (c) Gate-sequence segments of a single iteration. The decoding-dependent pulse modifies a single-qubit gate of the injection protocol. The full sequence is shown in Fig.~\ref{fig:gate_sequence}.
    }
    \label{fig:1}
\end{figure*}

Closing these control loops requires real-time orchestration and tight integration between the controller and the error decoder.
The controller generates pulses, acquires measurements, and executes low-latency logic through a Pulse Processing Unit (PPU) at quantum-real-time timescales~\cite{Ella2023}, while decoding is typically performed on separate classical hardware (e.g., a classical accelerator), connected through emerging low-latency interfaces~\cite{NVQLink2025}.
The resulting interplay of control, bidirectional communication, decoding, decision making, and feed-forward, which we refer to as controller-decoder orchestration, is a key enabler of logical non-Clifford circuits.
Several individual components have been demonstrated, including decoding-dependent feed-forward in Clifford circuits~\cite{Caune2026}, embedded decoders within the controller's FPGA~\cite{Yang2026}, and real-time control-flow primitives during QEC execution~\cite{RyanAnderson2021}.
Yet, to our knowledge, no prior system has demonstrated an integrated execution framework that combines heralded real-time decision making, decoding-dependent feed-forward, and real-time orchestration within a single non-Clifford logical workflow.

In this work, we demonstrate the real-time execution of iterative non-Clifford logical-circuit workflows using an integrated controller-decoder system, shown in Fig.~\ref{fig:1}(a).
Pre-generated measurement records corresponding to the execution of a non-Clifford circuit on a distance-3 surface code are streamed in real time to and from a quantum controller, Quantum Machines’ OPX1000, connected via a low-latency link to an NVIDIA CPU/GPU accelerator.
The accelerator performs logical decoding and returns the decoding outcome to the controller, which uses this information to modify subsequent circuit execution.
As a representative application, we implement logical iterative quantum phase estimation (QPE), shown in Figs.~\ref{fig:1}(b,c), whose execution combines heralded abort-and-retry angle injection and decoding-dependent feed-forward as part of the logical algorithm.
We characterize the end-to-end feed-forward latency, including communication, decoding, and processing of the results, and measure closed-loop latencies below $3.2~\mu\mathrm{s}$ for 90\% of the events in all configurations.
We further show that real-time decoder selection between an embedded decoder inside the PPU and an accelerator-based decoder significantly reduces the average latency, corresponding to the branching workflow illustrated in Fig.~\ref{fig:1}(a).
Finally, we verify the correctness of the workflow using both logical error-rate and phase-estimation metrics.
These results focus on demonstrating the controller-decoder orchestration capabilities required for the real-time execution of iterative non-Clifford logical circuits, rather than on optimizing a particular decoding algorithm, which could further improve the latencies and logical fidelities.

While the closed-loop feed-forward latency measured in this work does not influence the logical error rate of the demonstrated iterative circuit, it becomes increasingly important when scaling to multi-qubit non-Clifford logical computations.
Whenever one or more logical qubits remain active while a decoding decision is being made, decoding latency directly contributes to logical idle times and the associated accumulation of idle errors~\cite{Caune2026,kurman2025benchmarking}. 
At larger scales, excessive decoding latency can also lead to a backlog of undecoded syndrome data~\cite{Terhal2015}.
Considerable effort has therefore been devoted to low-latency decoding, including decoding algorithms that trade off decoding performance and latency~\cite{Higgott2025,DelfosseNickerson2021,Bausch2024}, AI-based pre-decoders~\cite{Chamberland2026}, schemes for scalable decoding~\cite{Skoric2023,Delfosse2020}, decoder architectures~\cite{wu2024lego}, GPU-accelerated decoder libraries~\cite{CUDAQQEC}, and dedicated hardware accelerators~\cite{Barber2025,Wu2025Micro}, as well as approaches that integrate decoding directly within the controller~\cite{Yang2026}.
In this context, the real-time decoder-selection mechanism implemented here seeks to balance decoding latency and decoding capability by dynamically choosing between an embedded decoder and an accelerator-based decoder.
Beyond decoding itself, achieving low feed-forward latency also requires low communication overhead and efficient PPU processing, highlighting tight controller-decoder integration as a key enabler of real-time non-Clifford logical circuits.

The rest of this article is organized as follows.
Section~\ref{sec:qpe} introduces the logical iterative QPE circuit and the real-time control capabilities it requires.
Section~\ref{sec:experimental} describes our experimental setup and how the circuit, decoders, and runtime workflow are implemented.
Section~\ref{sec:results} then shows the system in operation, characterizes its feed-forward latency, and verifies the accuracy of the logical estimation.
Finally, Section~\ref{sec:discussion} discusses the implications and limitations of this work and the path toward larger-scale non-Clifford demonstrations.

\section{Logical Iterative QPE as a Real-Time Control Workload}
\label{sec:qpe}

As a representative logical non-Clifford circuit, we consider the iterative version of quantum phase estimation (QPE). 
The goal of the algorithm is to estimate a single-qubit rotation angle $\theta$.
Using the reformulation of Griffiths and Niu~\cite{GriffithsNiu1996}, the standard $N$-qubit QPE circuit can be expressed as a sequence of $N$ logical iterations executed on a single qubit.
In each iteration, the qubit is prepared in an angle state, $|\theta_n\rangle = \frac{1}{\sqrt{2}}\left(|0\rangle + e^{i\theta_n}|1\rangle\right)$, determined by the outcomes of all previous iterations, and measured in the $X$ basis, where the resulting measurement outcome is used to update the state preparation of the subsequent iteration.
Denoting the measurement outcome of the $k$-th iteration by $M_k\in\{0,1\}$, the state prepared in iteration $n$ is
\begin{equation} 
    \theta_n = 2^{(N-n-1)} \theta - \sum_{k=0}^{n-1} M_k \frac{\pi}{2^{(n-k)}}. 
    \label{eq:theta_n} 
\end{equation}
After all $N$ iterations have been executed, $\theta$ can be estimated from the bit string $M_0M_1\cdots M_{N-1}$ (see an algorithm example in Appendix~\ref{app:phase-estimation}).
The following paragraphs explain the fault-tolerant implementation of this logical circuit and why it is a representative workload for studying real-time controller-decoder orchestration.

To prepare the logical states $|\theta_n\rangle$ required by iterative QPE, we use the hook-injection protocol~\cite{gidney2023hook}.
In this protocol, explained in detail in Fig.~\ref{fig:gate_sequence} and Appendix~\ref{app:gate-sequence}, the angle $\theta_n$ is encoded through a physical $R_x(\theta_n)$ rotation and injected into a logical patch that is subsequently grown for $d$ rounds.
The protocol includes a set of measurements that herald whether the state preparation is likely to be successful.
Rather than post-selecting successful preparations offline, the controller's PPU evaluates these outcomes in real time and executes an abort-and-retry loop: 
if any heralding measurement indicates failure, the preparation is immediately aborted and restarted from scratch with the same $\theta_n$; otherwise, execution proceeds to the subsequent logical operations.
Abort-and-retry is a common strategy for heralded state preparation.
It falls within the broad definition of repeat-until-success (RUS), but not within its narrow definition, in which a failed attempt leaves the system in a known state that is recovered through an outcome-dependent (if-else) branch rather than discarded~\cite{PaetznickSvore2014}.
Both are instances of the more general class of heralded protocols with real-time decision making, which exercise the real-time capabilities of measurement-conditioned branching and real-time loops.

After a successful injection, the protocol proceeds to a fault-tolerant logical measurement.
This is implemented using $d$ additional QEC rounds followed by a transversal $X$-basis readout of the data qubits. 
For the distance-3 implementation used here, the measurement produces a 21-bit record consisting of twelve syndrome measurements and nine data-qubit measurements.
Converting this record into the logical outcome $M_n$ requires dedicated decoding.
In iterative QPE, this decoded outcome enters the next subcircuit according to Eq.~\eqref{eq:theta_n}, modifying the angle of the subsequent state injection.
Consequently, the controller must transfer the measurement data to the decoder, wait for the decoded logical result, and use that result to determine the next iteration.
The logical sequence therefore exercises two additional capabilities: external decoding and decoding-dependent pulse modification.

Together, these capabilities extend beyond iterative QPE and capture key control patterns required by fault-tolerant non-Clifford computation.
The abort-and-retry workflow is representative of heralded state-preparation protocols such as magic-state injection~\cite{Li2015,gidney2023hook,Akahoshi2024} and cultivation~\cite{GidneyShuttyJones2024}, where measurement outcomes determine whether a prepared state should be accepted or discarded.
Likewise, feed-forward based on the decoding output plays a central role in gate-teleportation-based implementations of non-Clifford operations~\cite{GottesmanChuang1999,Litinski2019,Akahoshi2024}, a capability that goes beyond the demonstrated fault-tolerant non-Clifford experiments~\cite{Postler2022,Ye2023,Bluvstein2024,Bluvstein2025,Dasu2025,Daguerre2025,Rodriguez2025} that relied on post-selection.
While Clifford corrections can often be absorbed into a Pauli frame, non-Clifford protocols require decoded logical outcomes to influence subsequent circuit execution through active feed-forward~\cite{Fowler2012,Litinski2019,Skoric2023}.
Iterative QPE provides a particularly transparent realization of this requirement since the decoded outcomes accumulated throughout the computation directly modify the continuous control parameter $\theta_n$ of Eq.~\eqref{eq:theta_n} and therefore cannot be deferred to post-processing.

To summarize, the classical operations required by the circuit can be expressed through three generic real-time control capabilities:
(i) measurement-conditioned branching, exercised by the abort-and-retry state-preparation loop;
(ii) decoding on an external accelerator, exercised by the fault-tolerant logical measurement;
and (iii) decoding-dependent pulse modification, exercised by the logical feed-forward.
Table~\ref{tab:capabilities} summarizes how these capabilities map onto the components of the QPE circuit.

\begin{table}[t]
    \centering
    \caption{Real-time control capabilities exercised by the logical iterative QPE circuit.}
    \label{tab:capabilities}
    \footnotesize
    \setlength{\tabcolsep}{3.5pt}
    \begin{tabular}{@{}ll@{}}
        \toprule
        Enabling capability & QEC circuit component \\
        \midrule
        Measurement-conditioned branching & Angle injection  \\
        Decoding on an external accelerator & Fault-tolerant measurement \\
        Decoding-dependent pulse modification & Logical feed-forward \\
        \bottomrule
    \end{tabular}
\end{table}

The capabilities exercised here are sufficient for early non-Clifford logical circuits but do not yet encompass the full requirements of larger-scale fault-tolerant computation.
A key capability is low-latency feed-forward based on decoder outputs while logical qubits remain active, as demonstrated in Ref.~\cite{Caune2026}.
During decoding, a logical qubit may be forced to idle until the controller receives the decoding result, requiring additional QEC cycles and consequently increasing the probability of logical failure.
The acceptable feed-forward latency depends on the hardware platform, QEC code, logical protocol, non-Clifford gate implementation, and available quantum resources.
For superconducting fault-tolerant architectures, latency budgets are generally expected to be on the order of $10~\mu\mathrm{s}$ or below~\cite{Litinski2019,GidneyShuttyJones2024}.
Meeting such requirements demands efficient communication, orchestration, and control-system processing.
These system-level considerations are often absent from decoder benchmarks, which primarily focus on decoder throughput to avoid syndrome-processing backlogs in a scalable fault-tolerant computation~\cite{Terhal2015}.

Additional requirements arise in more complex non-Clifford workloads and based on the specific quantum hardware.
For example, atomic platforms require integration with optical-control systems to detect atom loss, reload qubits, and coordinate atom rearrangement during computation~\cite{Bluvstein2025,Bluvstein2024}.
In lattice-surgery architectures, probabilistic magic-state preparation requires runtime decisions regarding which prepared states are consumed, by which logical qubits, and along which routing paths~\cite{Litinski2019}.
Decoder workloads may likewise be dynamic, with decoding tasks and their dependencies determined by previous logical outcomes~\cite{kurman2026shor,wu2024lego}, while many logical qubits may be decoded concurrently using parallel-window schemes~\cite{Skoric2023}.
Future fault-tolerant processors may also employ multiple synchronized controllers that exchange decoded logical outcomes, Pauli-frame updates, and other classical information.
Nevertheless, these workloads are composed of the same fundamental capabilities demonstrated here, namely branching, decoding, feed-forward, and controller coordination.
Scaling therefore primarily increases the volume of classical information and the number of concurrent real-time flows rather than introducing fundamentally different control capabilities.

Overall, iterative QPE provides a compact benchmark that exercises the controller-decoder capabilities while remaining experimentally accessible.
The non-Clifford circuit is sufficiently small to be fully simulated, yet its output is an application-level quantity that is sensitive to failures along both the quantum and classical execution paths, enabling end-to-end validation of the complete controller-decoder workflow.
Furthermore, for the Clifford instance $\theta=\pi/4$, the ideal output is deterministic and directly yields the logical error per subcircuit. 
Finally, current quantum hardware is sufficiently mature to implement this workload once integrated with the proposed architecture.

\section{Experimental Implementation}
\label{sec:experimental}

\subsection{Experimental Platform}

The demonstration combines two hardware components. 
Quantum Machines' OPX1000 serves as the quantum controller, where its PPU executes the analog pulse sequence, orchestrates all experiment logic including the abort-and-retry control flow and decoding-dependent feed-forward, and implements a local decoder.
The full MWPM decoding is performed on a decoding server, an NVIDIA GH200 Grace-Hopper Superchip, which hosts the decoder as a C++ application running on its CPU.
Communication between the PPU and the decoding server uses fixed-format classical packets sent over an RDMA-capable network interface card (NIC), which bypass the host CPU and operating-system network stack to achieve low latency.
We use Quantum Machines' Quantum Orchestration Platform (QOP) and Open Acceleration Stack (OAS) to build the workflow of the controller, the decoder, and their communication; representative code listings are provided in Appendix~\ref{app:code}.

\subsection{Offline Preparation}

Before execution, the target circuit is simulated under a realistic noise model and the controller and decoder programs are compiled offline.
Both the measurement samples and the decoder are derived from a common Stim circuit~\cite{gidney2021stim}, further explained in Appendices~\ref{app:simulation} and~\ref{app:decoder}, and Fig.~\ref{fig:appendix1}.
First, a Stim circuit is constructed to enable automatic generation of a PyMatching-based decoder and to verify the methodology on purely Clifford circuits.
The corresponding detector error model is then used to generate an MWPM decoding graph via PyMatching~\cite{Higgott2025}.

To emulate the non-Clifford experiment, we use the Qiskit Aer~\cite{qiskit2024} statevector simulator (and Stim for Clifford injection angles) that simulates the physical circuit shown in Fig.~\ref{fig:gate_sequence}.
Representative measurement samples are generated for all seven injection angles required for the $N=3$ experiment, with error rates $p = 0.1\%$ and $p = 0.3\%$.
The noise model applies two-qubit depolarizing errors of rate $p$ after every two-qubit gate, measurement bit-flips of rate $p$, and single-qubit depolarizing errors of rate $p/10$ after every single-qubit gate (Appendix~\ref{app:simulation}).
The resulting sample bank is stored on the server and streamed to the controller during runtime in place of a live quantum processor.

\subsection{Decoder Implementations}
\label{sec:decoders}

Since the fault-tolerant stabilizer structure and its error mechanisms are independent of the classically selected injection angle, a single MWPM decoding graph is valid for all injection angles used in the experiment.
The MWPM decoder is implemented as a C++ executable running on the NVIDIA server.
Upon receiving a measurement packet from the controller, it unpacks the syndrome data, performs decoding, and returns the decoded logical measurement outcome.
In addition to the MWPM decoder, we implemented a second server-side decoder: a full-input lookup-table (LUT) decoder indexed by the 21-bit measurement word (Appendix~\ref{app:cpp-lut}).
This decoder was used to demonstrate another possible degree of orchestration where the decoding algorithm executed by the decoder can be chosen in real time by the controller (by adding a dedicated algorithm-select bit (bit 21) to the decoding packet), without modifying or restarting the decoder application.

To enable an even faster decoding route, we implemented a lightweight LUT decoder embedded directly on the OPX1000's PPU.
This internal decoder is used to reduce the average latency since the two-way communication is not needed.
This decoding path is chosen whenever all to-be-decoded ancillary syndrome measurements are zero, allowing the logical value to be inferred by decoding only the data-qubit measurements (see details in Appendix~\ref{app:decoder}).
Such a hybrid approach allows the PPU to dynamically select the lowest-latency decoding path without compromising logical accuracy.
To further demonstrate orchestration capabilities, two levels of decoder selection are implemented: a path-select flag evaluated in QUA chooses between the embedded and the server decoders, and, on the server path, an algorithm-select bit in the packet chooses between MWPM and full-input LUT decoding (see Appendix~\ref{app:cpp-lut}).

\subsection{Runtime Execution}

The real-time QUA program executes on the OPX1000's PPU, which implements the abort-and-retry control flow, packet formatting, decoder selection, and adaptive feed-forward.
The abort-and-retry workflow is built with the same real-time constructs that support RUS in its narrow sense: a failed attempt is re-routed through real-time if-else conditioning.
The OPX1000 communicates with the decoding server through bidirectional packet streams over an RDMA link, which allows it to initiate programs on the server in real time.
This RDMA-based mechanism also underlies the integration with NVIDIA NVQLink~\cite{NVQLink2025} through the CUDA-Q realtime API~\cite{CUDAQRealtime2026}, which enables controller-decoder packet exchange and real-time decoding with the CUDA-Q QEC decoding server~\cite{NVIDIA2026DecodingServer,QM2026CudaqQEC}.

\begin{figure}[t]
    \centering
    \includegraphics[width=\columnwidth]{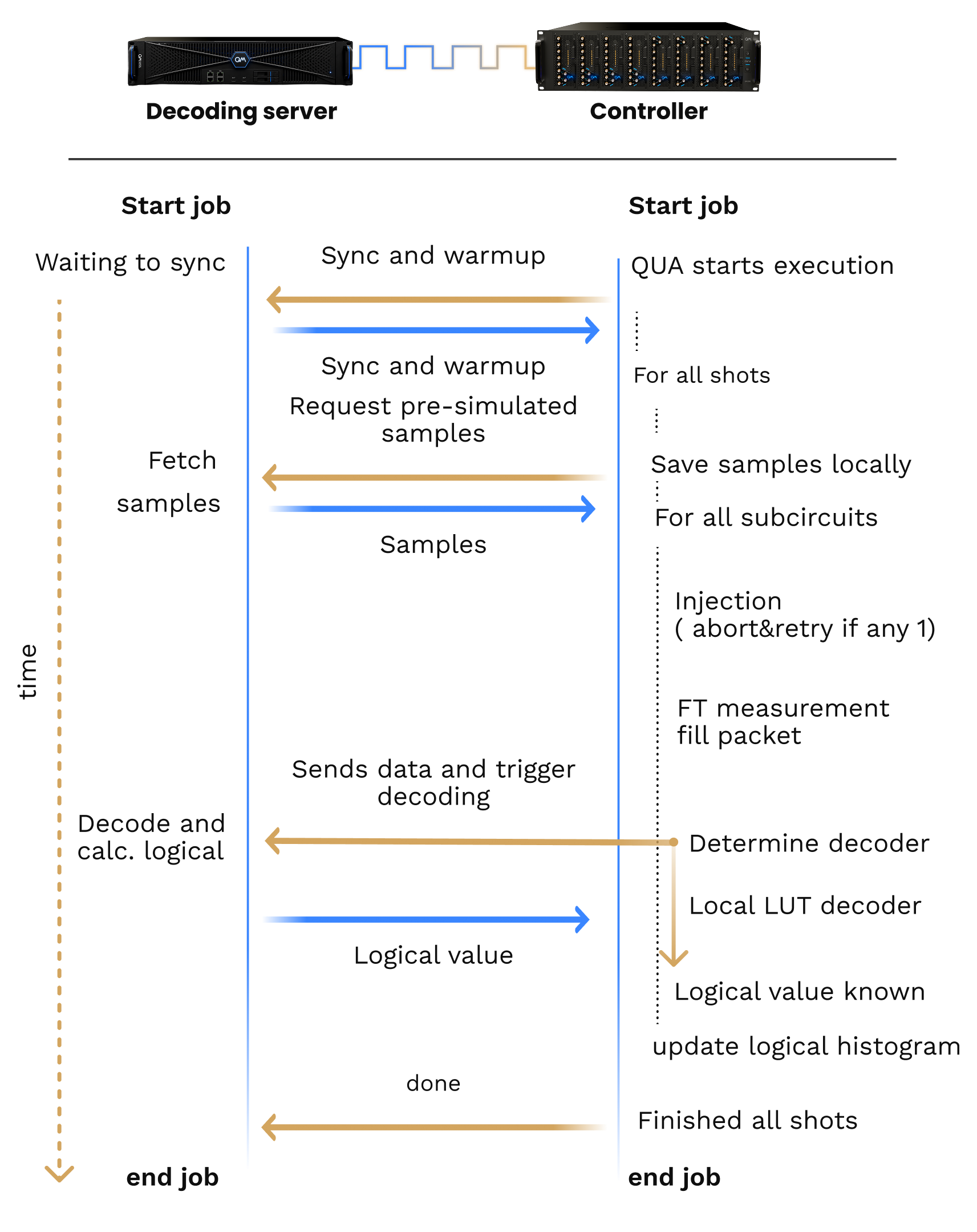}
    \caption{Runtime execution flow of the controller-decoder system.
    Following a handshake, each shot begins with loading a batch of pre-simulated measurements into the controller's PPU followed by the iterative QPE sequence.
    For each iteration, the PPU computes the next injection angle, performs state injection using abort-and-retry, executes a fault-tolerant logical measurement, and generates a measurement packet.
    Using a measurement-based path-select flag, the packet is decoded either locally by the embedded LUT decoder or sent to the decoding server, where decoding is initiated as the packet arrives.
    The decoded logical outcome is returned to the PPU, which updates the QPE histogram and computes the next injection angle according to Eq.~\eqref{eq:theta_n}, closing the controller-decoder feedback loop.}
    \label{fig:runtime}
\end{figure}

Figure~\ref{fig:runtime} summarizes the runtime information flow, which implements the procedures of Section~\ref{sec:qpe}.
At the beginning of each shot, the PPU requests and receives from the server a block of pre-simulated measurements and stores them in a local buffer containing sufficient samples for all possible injection attempts.
Each restart draws a new set of pre-simulated measurements from this buffer, in place of measuring real qubits.
After the packet of physical measurements is filled, the PPU selects between the internal and external decoders.
Then, once the logical outcome is known to the PPU, it is stored as a control-flow variable and used within the control logic to update the subsequent injection angle according to Eq.~\eqref{eq:theta_n}.
The full procedure is repeated for 10{,}000 shots at each physical error rate and target injection angle.

Altogether, these components demonstrate a low-latency hybrid quantum-classical workflow in which quantum measurements trigger classical decoding and the resulting logical outcomes are immediately fed back to the controller and change the analog sequence flow.
While demonstrated here in the context of non-Clifford QEC circuits, the same low-latency quantum-classical infrastructure is relevant to a broader class of adaptive quantum workloads such as automated calibration~\cite{Kelly2018}, system characterization~\cite{Berritta2024}, code adaptation~\cite{Siegel2023}, and reinforcement-learning control~\cite{Sivak2023,Sivak2026}.

\section{Experimental Results}
\label{sec:results}

\begin{figure*}[t]
    \centering
    \includegraphics[width=\textwidth]{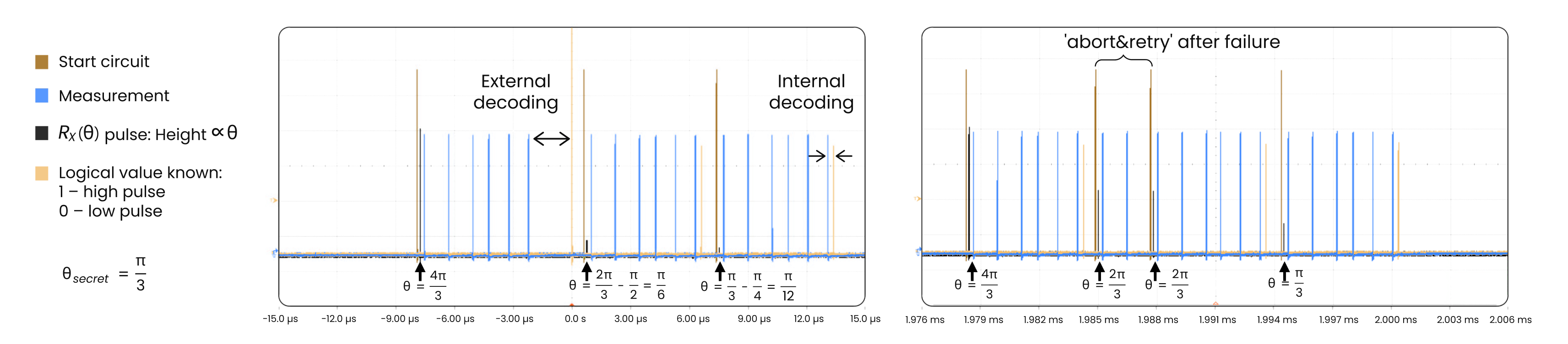}
    \caption{Oscilloscope traces of the controller analog outputs during representative shots with $\theta=\pi/3$.
    Left: decoding-dependent feed-forward.
    Injection-marker amplitudes (black) are set by Eq.~\eqref{eq:theta_n}; logical outcomes become available at the logical-known marker (light gold; high for 1, low for 0).
    The closed-loop latency is the interval from the final measurement marker (blue) to the logical-known marker.
    Right: abort-and-retry.
    At the second subcircuit, the repetition of the subcircuit-start marker, the injection marker, and six measurement markers is the time-domain signature of the abort-and-retry process.
    The example shots correspond to logical outcomes ``001'' (left) and ``000'' (right).}
    \label{fig:scope}
\end{figure*}

To evaluate the system performance, we examine complementary metrics: an oscilloscope marker pulse visualization, decoding-dependent feed-forward latency measurements (across the two decoding paths), and the accuracy of the logical circuit. 
Together, these quantify both the correctness of the hybrid quantum-classical workflow and its ability to execute adaptive non-Clifford QEC circuits with decoding-dependent feed-forward within experimentally relevant latency constraints.

\subsection{Runtime Visualization}

Figure~\ref{fig:scope} provides a direct time-domain view of the hybrid quantum-classical execution flow, illustrating both decoding-dependent feed-forward and abort-and-retry operation during representative shots.
Four marker pulses are displayed: a subcircuit-start (gold), a representative measurement (blue), the angle-injection $R_x(\theta_n)$ whose amplitude is proportional to the injected angle (black), and a logical-known (light gold) indicating the instant at which the decoded logical value becomes available to the controller's PPU.
The latter two signals directly visualize the feed-forward process. 
The decoded logical value determines both the amplitude of the subsequent injection marker and the level of the logical-known marker, allowing the adaptive evolution of the circuit to be observed directly on the oscilloscope.
Notably, the angle-injection and logical-known signals used in this work originate from different controller subsystems (front-end modules), yet decoded information is made available to both in real time, whether generated by the external decoding server or by the embedded decoder in the PPU. 

The latency of the decoding stage is visible as the interval between the final measurement marker and the logical-known marker.
Two clearly distinct latency classes are observed, corresponding to local FPGA decoding and MWPM decoding on the decoding server (see Fig.~\ref{fig:LUT_decoding}).
In the right panel, a repeated angle-injection attempt confirms correct operation of the abort-and-retry protocol: a failed syndrome check immediately triggers re-execution of the injection sequence before the remainder of the shot proceeds.
The observed restart latency is approximately 200~ns, consistent with the real-time control capabilities of the OPX1000.

\subsection{Latency Analysis}

\begin{figure}[!b]
    \centering
    \includegraphics[width=\columnwidth]{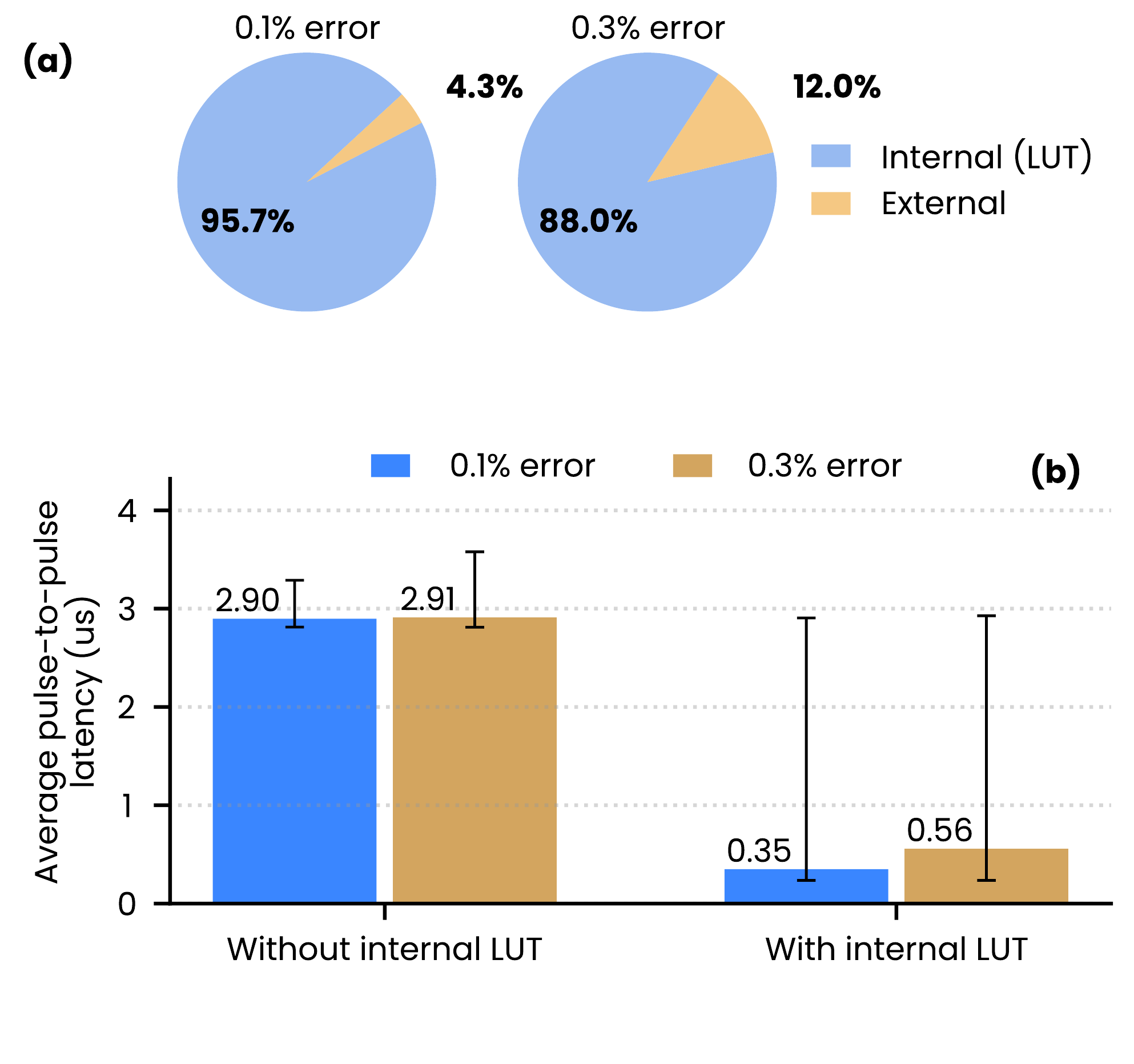}
    \caption{Latency reduction enabled by real-time decoder selection. 
    (a) Relative usage of an internal (light blue) and server decoder (light orange). 
    (b) Feed-forward latency with and without an internal decoder.  Error bars: semi-deviations below and above the mean, $\sigma_\pm = \sqrt{\langle (t - \bar{t})^2 \rangle_{t \gtrless \bar{t}}}$. 
    When including an internal LUT, the bottom error bar corresponds to the internal decoding latency of 236~ns, while the top error bar corresponds to the latency of the external path.}
    \label{fig:LUT_decoding}
\end{figure}

\begin{figure*}[t]
    \centering
    \includegraphics[width=\textwidth]{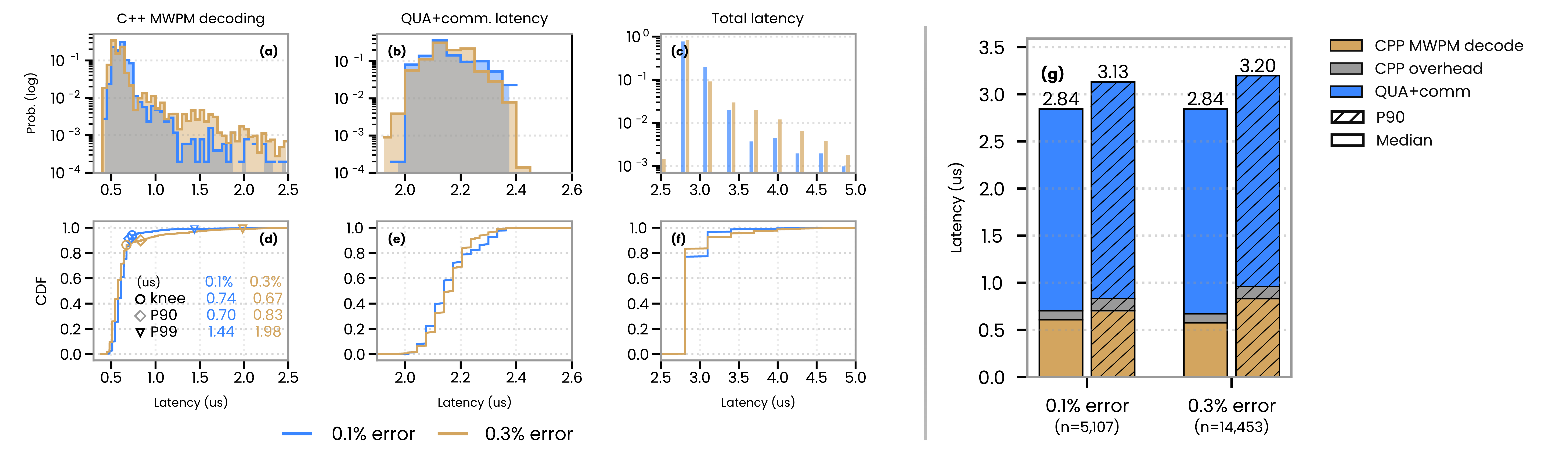}
    \caption{Latency distributions of the external decoding path. 
    (a)--(c): probability distributions of the C++ MWPM decoding time, the QUA-and-communication latency, and their sum including the C++ overhead from receiving the packet to sending it back (total latency), for $p=0.1\%$ and $p=0.3\%$. 
    (d)--(f): cumulative distributions of (a)--(c), respectively.
    (g): latency budget, broken down into the C++ MWPM decode time, C++ overhead, and QUA-and-communication time, reported as both the median and the 90th percentile (P90), over $n=5{,}107$ ($p=0.1\%$) and $n=14{,}453$ ($p=0.3\%$) events.}
    \label{fig:external_latency}
\end{figure*}

Figure~\ref{fig:LUT_decoding} summarizes the average decoding-dependent feed-forward latency, with and without the LUT decoder, aggregated over all shots and target angles.
Without the internal decoder, the average latency is approximately 2.9~$\mu$s for both examined physical error rates, which includes the MWPM decoding time, the communication latency, and the C++ overhead from receiving the packet to sending it back.
The decoder-selection scheme opens the opportunity for an internal LUT decoder that reduces the average latency to 349~ns at a physical error rate of 0.1\% and 558~ns at 0.3\%.
This reduction results from the constant-time LUT decoding latency of 236~ns together with utilization rates of 95.7\% and 88\%, respectively.

Integrating a decoder within the PPU enables many decoding events to be resolved locally, avoiding the communication and software-processing overhead associated with external decoding.
Controller-embedded decoding was recently demonstrated in Ref.~\cite{Yang2026}, achieving a decoding-dependent feed-forward latency of 550~ns.
Here, we extend this concept by orchestrating between multiple decoding paths in real time, resolving a large fraction of decoding events using the lowest-latency available path.
Although LUT decoding, and controller-embedded decoders more generally, are not scalable general-purpose solutions, they remain well suited to bounded decoding tasks that fit within available FPGA resources.
While this class of workloads is expected to shrink as QEC systems scale, dedicated protocols of fixed decoding task size, such as magic-state cultivation~\cite{GidneyShuttyJones2024}, may benefit greatly from embedded decoders, as low feed-forward latency corresponds to high magic-state-generation throughput.

Figure~\ref{fig:external_latency} examines the latency breakdown of the external decoding path.
Subplots (a)--(c) present the probability distribution breakdown of the C++ decoding time (a, measured in the server clock), the total feed-forward latency (c, measured in the OPX1000 clock), and the QUA-and-communication latency (b, obtained by subtracting from (c) both (a) and the C++ overhead), while subplots (d)--(f) present the corresponding cumulative distributions.
In terms of the MWPM decoding latency, both error rates resolve $\approx$85\% of the events within 670~ns, after which the 0.1\% error rate continues to rise steeply, reaching 90\% at 0.70~$\mu$s and 99\% at 1.44~$\mu$s, while the 0.3\% error rate develops a longer tail, reaching 90\% only at 0.83~$\mu$s and 99\% at 1.98~$\mu$s.
The QUA-and-communication latency shows a typical distribution of between $2~\mu\mathrm{s}$ and $2.4~\mu\mathrm{s}$, which leads to a total feed-forward latency that is 2.84~$\mu\mathrm{s}$ for above 75\% of the cases in both error rates and below 3.2~$\mu\mathrm{s}$ for 90\% of the cases.
This latency budget is also presented in Fig.~\ref{fig:external_latency}(g), showing that in this minimal example the total latency is dominated by the QUA-and-communication overhead rather than by the MWPM decoding itself.

Notably, neither the controller nor the decoder needs knowledge of the other's internal implementation.
Nevertheless, they are logically interconnected.
Just as the decoder's outputs influence subsequent controller execution, the controller-provided inputs can also modify the decoding path taken within the decoder.
To illustrate this flexibility, we implemented a second server-side decoder based on the full-input LUT decoder (256~KiB), selected through a dedicated algorithm-select bit (bit 21) in the decoding packet (Appendix~\ref{app:cpp-lut}).
Its decoding latency is below 100~ns for 99\% of events, yielding a closed-loop latency of 2.52~$\mu$s (median) and 2.58~$\mu$s (P90) at both error rates (Fig.~\ref{fig:external_latency_lut}).
These results highlight the flexibility of the controller-decoder architecture, which can dynamically select among multiple decoding strategies between various classical hardware units and algorithms while maintaining a common real-time execution workflow, a decoupling also adopted by NVIDIA's CUDA-Q QEC decoding server~\cite{NVIDIA2026DecodingServer}.

\subsection{Logical Estimation Accuracy}

\begin{figure}[t]
    \centering
    \includegraphics[width=\columnwidth]{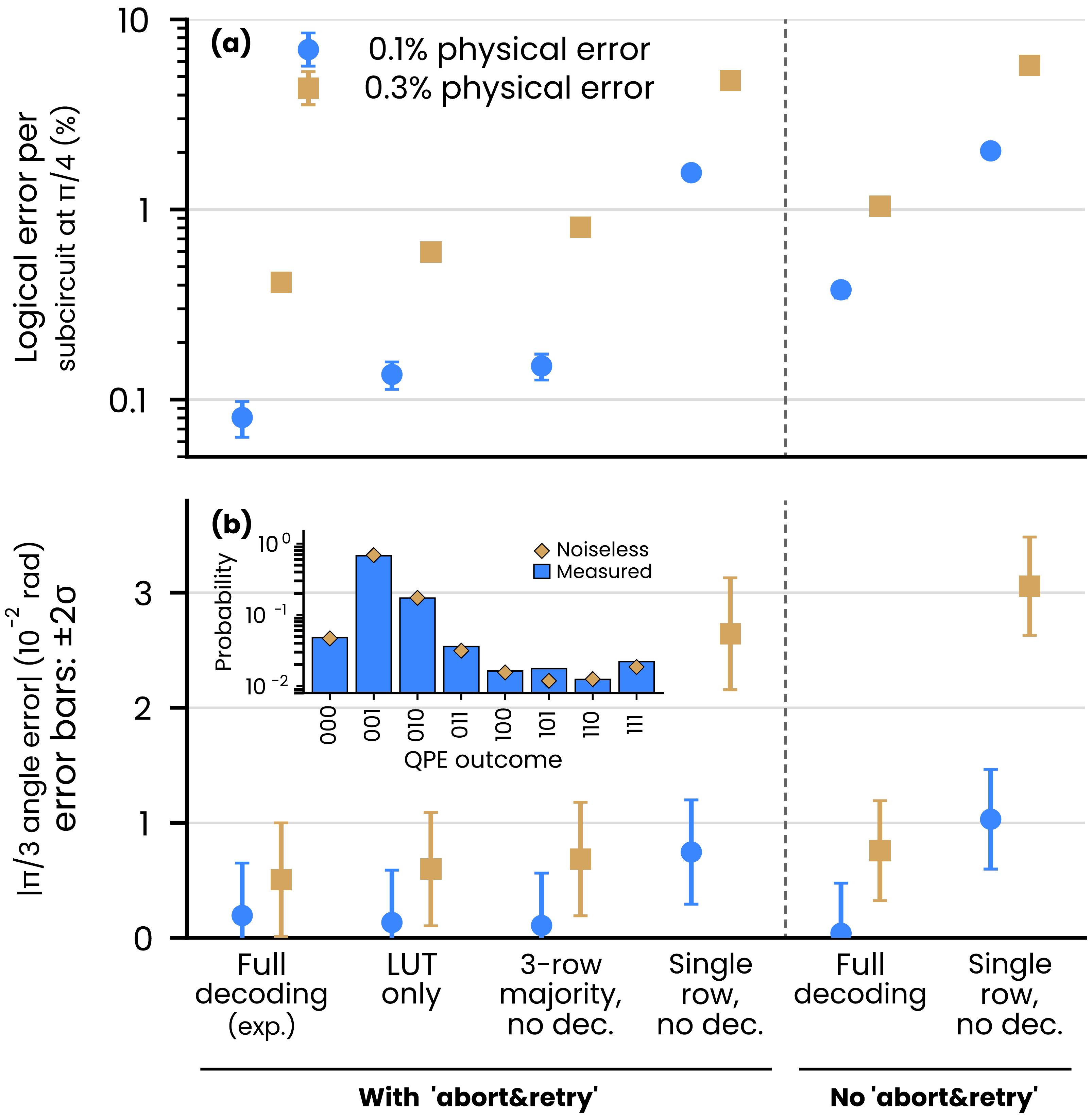}
    \caption{Contribution of decoding and abort-and-retry to QPE performance, at 0.1\% and 0.3\% physical error.
    First column: experiment; other columns: simulation with the stated components removed.
    (a) Logical error per subcircuit at phase $\pi/4$ ($1\sigma$ error bars).
    (b) Absolute phase-estimation error at $\pi/3$ ($\pm2\sigma$ error bars). Inset: example of a measured QPE-outcome histogram (bars) compared with the noiseless distribution (diamonds).}

    \label{fig:ablation}
\end{figure}

As a final validation, we evaluate the accuracy of the logical QPE circuit and its constituent components.
To determine the logical error per subcircuit, we execute the QPE circuit for the Clifford instance $\theta=\pi/4$, for which the ideal outcome is deterministically ``001''.
The resulting logical error per subcircuit is shown in Fig.~\ref{fig:ablation}(a).
Using all real-time workflows on the experimental hardware, we obtain logical errors per subcircuit of $(0.080\pm0.017)\%$ and $(0.41\pm0.04)\%$ at physical error rates of $0.1\%$ and $0.3\%$, respectively, in agreement with offline Python-based decoding of the same execution flow.
The logical error values are consistent with the expected performance of a distance-3 hook-injection gadget at comparable physical error rates (e.g., Fig.~6 of Ref.~\cite{gidney2023hook}).

To quantify the contribution of each component of the flow, we progressively remove or simplify parts of the workflow. 
Using only internal decoding increases the logical error per subcircuit by a factor of 1.3--1.4. 
Eliminating decoding entirely while retaining a majority-vote estimate of the logical value increases the error by a further factor of 1.1--1.35, while determining the logical value from a single row increases the error by an additional factor of 6--10.
We also find that without the abort-and-retry procedure the logical error per subcircuit increases by a factor of 2.3--3.8 when retaining full decoding, and, as expected, disabling both decoding and abort-and-retry produces the highest error rates, reaching a few percent (a factor of 13--21 larger than the full workflow).
These worst-case error rates remain relatively small because of the short circuit depth and low physical error rates considered here.
We expect the performance gap between the complete workflow and the simplified variants to grow substantially for larger circuits and higher physical error rates.

Figure~\ref{fig:ablation}(b) presents the same analysis for a non-Clifford instance with an ideal phase of $\theta=\pi/3$, comparing this angle with the angles estimated from the obtained logical-outcome histogram (an example histogram is shown in the inset, and further in Fig.~\ref{fig:logical_histogram}).
The angle estimates are obtained using the maximum-likelihood procedure described in Appendix~\ref{app:phase-estimation}, which accounts for the finite number of shots and the non-uniform distribution of outcomes.
For both physical error rates, the experimentally estimated angle agrees with the injected value within the reported $2\sigma$ confidence interval. 
However, removing either the external decoding or abort-and-retry component causes the estimated angle to deviate from the ideal value by more than $2\sigma$ at a physical error rate of $0.3\%$.

Notably, the accurate estimation of the injected angle at a physical error rate of $0.1\%$, and the reasonable accuracy maintained even as the logical error per subcircuit approaches the percent level, illustrate an important property of non-Clifford quantum algorithms:
useful computational results can often be obtained without perfectly error-free logical execution.
Because different applications tolerate different levels of computational error, application-level accuracy requirements ultimately determine the required logical error rate, potentially reducing the resources needed for fault-tolerant computation through smaller codes, shorter circuits, or simpler decoding strategies, consistent with the observations of Ref.~\cite{kurman2026shor}.
Overall, these results validate the complete hybrid quantum-classical execution chain, including abort-and-retry control flow, controller-side processing, external decoding, and adaptive feed-forward.
Taken together, they show that distributed controller-decoder architectures can execute early non-Clifford logical workloads while maintaining computation-level correctness across the full quantum-classical control loop.

\section{Discussion}
\label{sec:discussion}

Rather than introducing a new decoding algorithm or fault-tolerant protocol, this work demonstrates a controller-decoder infrastructure required for the execution of non-Clifford fault-tolerant workloads. 
We have shown that the classical operations required by a non-Clifford QEC circuit (real-time decoding, decoding-dependent feed-forward, and dynamic control-flow decisions) can be executed within a single shot, so that quantum measurements and their decoding directly influence subsequent quantum operations.
The logical-estimation, latency, and oscilloscope measurements jointly validate the complete execution chain of a non-Clifford QEC application, including fault-tolerant syndrome extraction, real-time decoding, abort-and-retry state injection, measurement-dependent decoder selection, and adaptive feed-forward of gate parameters.
The achieved closed-loop latencies of below $3.2~\mu\mathrm{s}$ for external MWPM decoding ($2.58~\mu\mathrm{s}$ with an accelerator-hosted LUT) and $236~\mathrm{ns}$ for a decoder embedded in the controller's logic show that logical information can be processed and returned to the controller on timescales compatible with the underlying QEC protocol.
These results indicate that the controller-decoder infrastructure required for early non-Clifford fault-tolerant quantum computation can be realized using current-generation hardware.

Because the controller-decoder architecture is decoupled from any specific error-correcting code, decoding algorithm, or qubit modality, the same framework can support a broad range of fault-tolerant workloads, with non-Clifford circuits representing a particularly demanding class of applications.
The real-time workflows, including magic-state factories~\cite{Litinski2019}, lattice-surgery routing, and dynamically scheduled decoding~\cite{wu2024lego}, are built from the same three primitives exercised here:
branching on measurement outcomes, offloading computation to an accelerator within a latency budget, and updating subsequent operations from an accumulated classical state.
Scaling primarily increases the volume of classical data and the number of concurrent workflows rather than changing these underlying interactions.
The same controller-decoder architectural pattern can also be applied to other error-correcting codes (such as quantum low-density parity-check codes), other decoding algorithms (as reflected in the CUDA-Q QEC decoding server~\cite{NVIDIA2026DecodingServer,QM2026CudaqQEC}), and other computation primitives, such as transversal-gate architectures~\cite{Cain2024,Zhou2024,Bluvstein2025}.
The latency budget, however, is platform dependent.
For superconducting systems, with cycle times of roughly one microsecond~\cite{GoogleQAI2025}, decoders are often optimized for low latency at the expense of decoding accuracy.
In contrast, the millisecond-scale cycles of trapped-ion and neutral-atom systems leave ample time for more computationally demanding decoders, making communication and control overheads a comparatively small fraction of the available budget.
In these cases, decoding algorithms such as neural-network~\cite{Bausch2024,Yang2026,Chamberland2026}, Union-Find~\cite{DelfosseNickerson2021}, tensor-network~\cite{Bravyi2014}, application-specific decoders~\cite{Barber2025,Wu2025Micro}, and hierarchical decoding~\cite{Delfosse2020} can all be integrated within the same controller-decoder framework, several of them through existing decoder libraries~\cite{CUDAQQEC}.

This work has several limitations, mainly because the controller-decoder workflow was exercised using replayed measurement outcomes rather than a live quantum processor.
Specifically, the reported latencies exclude readout integration and discrimination, the logical qubit never idled while decoding was performed, and timing was validated through controller marker outputs rather than through module-specific physical quantum operations.
In addition, the measurement outcomes were drawn from a sample bank generated using a uniform circuit-level noise model, from which the decoder was also automatically derived, effectively providing exact knowledge of the underlying noise processes.
Real devices exhibit non-uniform, drifting, correlated, and leakage errors that can affect both logical performance and decoder behavior, motivating a close integration between calibration outputs and decoding models~\cite{GoogleQAI2025}.
Consequently, the reported logical errors per subcircuit should be interpreted primarily as a validation of the execution chain.
Furthermore, because the methodology relies on classically simulating non-Clifford circuits, the demonstrated decoding tasks were limited to a distance-3 surface-code patch, and the reported latencies should therefore be viewed as a lower bound for larger codes, multi-patch operations, and more demanding decoding workloads.
While near-Clifford techniques~\cite{Bravyi2019,Takada2026,Chase2026} can extend the range of classically tractable circuits, general simulation remains exponentially costly in the number of non-Clifford operations.
Beyond this regime, pre-generated measurement records cease to provide a faithful validation method, and the quantum processor itself becomes the reference, with verification relying on Clifford instances and known-answer tests.

Several steps remain toward the execution of large-scale non-Clifford logical circuits.
The first is to replace the sample-bank methodology with live measurements from a QEC-capable processor, with active logical qubits throughout the decoding process so that feed-forward latency contributes directly to the logical error budget~\cite{kurman2025benchmarking}.
The next step is to move beyond single-patch operations.
Lattice surgery has recently progressed from repetition-code demonstrations~\cite{Besedin2026} to logical entanglement and teleportation of states and gates between surface-code patches~\cite{Harper2026,Hofele2026}.
Adding heralded magic-state preparation and decoding-dependent feed-forward would enable non-Clifford gate teleportation~\cite{Litinski2019,Akahoshi2024}, including logical-level decoding-dependent branching, which is the main building block for the fully fault-tolerant computation flow.
Such protocols introduce new controller-decoder requirements, including streaming or windowed decoding of merged patches~\cite{Skoric2023, NVIDIA2026DecodingServer}, outcome-dependent decoding workloads with multiple concurrently idle logical qubits~\cite{kurman2026shor,wu2024lego}, per-region decoder selection, and synchronization of outcomes and Pauli frames across distributed controllers.
The gate sequence with the real-time classical processing could also be expressed with abstract software frameworks and compiled to pulse-level QUA ~\cite{QM2026NVQLinkGuide}, with decoders invoked through a realtime API (e.g., CUDA-Q realtime~\cite{CUDAQRealtime2026}).
Overall, the controller-decoder orchestration demonstrated here provides a foundation for the workflows needed for non-Clifford QEC computation, alongside the developments in quantum hardware, QEC codes, and decoding infrastructure.

\bibliographystyle{IEEEtran}
\bibliography{references}

% Generated by IEEEtran.bst, version: 1.14 (2015/08/26)
\begin{thebibliography}{10}
\providecommand{\url}[1]{#1}
\csname url@samestyle\endcsname
\providecommand{\newblock}{\relax}
\providecommand{\bibinfo}[2]{#2}
\providecommand{\BIBentrySTDinterwordspacing}{\spaceskip=0pt\relax}
\providecommand{\BIBentryALTinterwordstretchfactor}{4}
\providecommand{\BIBentryALTinterwordspacing}{\spaceskip=\fontdimen2\font plus
\BIBentryALTinterwordstretchfactor\fontdimen3\font minus
  \fontdimen4\font\relax}
\providecommand{\BIBforeignlanguage}[2]{{%
\expandafter\ifx\csname l@#1\endcsname\relax
\typeout{** WARNING: IEEEtran.bst: No hyphenation pattern has been}%
\typeout{** loaded for the language `#1'. Using the pattern for}%
\typeout{** the default language instead.}%
\else
\language=\csname l@#1\endcsname
\fi
#2}}
\providecommand{\BIBdecl}{\relax}
\BIBdecl

\bibitem{AharonovBenOr2008}
D.~Aharonov and M.~Ben-Or, ``Fault-tolerant quantum computation with constant
  error rate,'' \emph{SIAM Journal on Computing}, vol.~38, no.~4, pp.
  1207--1282, 2008.

\bibitem{Dennis2002}
E.~Dennis, A.~Kitaev, A.~Landahl, and J.~Preskill, ``Topological quantum
  memory,'' \emph{Journal of Mathematical Physics}, vol.~43, no.~9, pp.
  4452--4505, 2002.

\bibitem{Fowler2012}
A.~G. Fowler, M.~Mariantoni, J.~M. Martinis, and A.~N. Cleland, ``Surface
  codes: Towards practical large-scale quantum computation,'' \emph{Phys. Rev.
  A}, vol.~86, p. 032324, 2012.

\bibitem{Terhal2015}
B.~M. Terhal, ``Quantum error correction for quantum memories,'' \emph{Reviews
  of Modern Physics}, vol.~87, no.~2, pp. 307--346, 2015.

\bibitem{Krinner2022}
S.~Krinner, N.~Lacroix, A.~Remm, A.~Di~Paolo, E.~Genois, C.~Leroux,
  C.~Hellings, S.~Lazar, F.~Swiadek, J.~Herrmann, G.~J. Norris, C.~K. Andersen,
  M.~Mueller, A.~Blais, C.~Eichler, and A.~Wallraff, ``Realizing repeated
  quantum error correction in a distance-three surface code,'' \emph{Nature},
  vol. 605, no. 7911, pp. 669--674, 2022.

\bibitem{Zhao2022}
Y.~Zhao, Y.~Ye, H.-L. Huang, Y.~Zhang, D.~Wu, H.~Guan, Q.~Zhu, Z.~Wei, T.~He,
  S.~Cao, F.~Chen, T.-H. Chung, H.~Deng, D.~Fan, M.~Gong, C.~Guo, S.~Guo,
  L.~Han, N.~Li, S.~Li, Y.~Li, F.~Liang, J.~Lin, H.~Qian, H.~Rong, H.~Su,
  L.~Sun, S.~Wang, Y.~Wu, Y.~Xu, C.~Ying, J.~Yu, C.~Zha, K.~Zhang, Y.-H. Huo,
  C.-Y. Lu, C.-Z. Peng, X.~Zhu, and J.-W. Pan, ``Realization of an
  error-correcting surface code with superconducting qubits,'' \emph{Physical
  Review Letters}, vol. 129, no.~3, p. 030501, 2022.

\bibitem{GoogleQAI2023}
{Google Quantum AI}, ``Suppressing quantum errors by scaling a surface code
  logical qubit,'' \emph{Nature}, vol. 614, no. 7949, pp. 676--681, 2023.

\bibitem{GoogleQAI2025}
{Google Quantum AI and Collaborators}, ``Quantum error correction below the
  surface code threshold,'' \emph{Nature}, vol. 638, no. 8052, pp. 920--926,
  2025.

\bibitem{daSilva2024}
A.~Paetznick, M.~P. da~Silva, C.~Ryan-Anderson, J.~M. Bello-Rivas, J.~P.
  Campora~III, A.~Chernoguzov, J.~M. Dreiling, C.~Foltz, F.~Frachon, J.~P.
  Gaebler, T.~M. Gatterman, L.~Grans-Samuelsson, D.~Gresh, D.~Hayes, N.~Hewitt,
  C.~Holliman, C.~V. Horst, J.~Johansen, D.~Lucchetti, Y.~Matsuoka, M.~Mills,
  S.~A. Moses, B.~Neyenhuis, A.~Paz, J.~Pino, P.~Siegfried, A.~Sundaram,
  D.~Tom, S.~J. Wernli, M.~Zanner, R.~P. Stutz, and K.~M. Svore,
  ``Demonstration of logical qubits and repeated error correction with
  better-than-physical error rates,'' arXiv:2404.02280, 2024.

\bibitem{Erhard2021}
A.~Erhard, H.~Poulsen~Nautrup, M.~Meth, L.~Postler, R.~Stricker, M.~Stadler,
  V.~Negnevitsky, M.~Ringbauer, P.~Schindler, H.~J. Briegel, R.~Blatt,
  N.~Friis, and T.~Monz, ``Entangling logical qubits with lattice surgery,''
  \emph{Nature}, vol. 589, no. 7841, pp. 220--224, 2021.

\bibitem{RyanAnderson2024}
C.~Ryan-Anderson, N.~C. Brown, C.~H. Baldwin, J.~M. Dreiling, C.~Foltz, J.~P.
  Gaebler, T.~M. Gatterman, N.~Hewitt, C.~Holliman, C.~V. Horst, J.~Johansen,
  D.~Lucchetti, T.~Mengle, M.~Matheny, Y.~Matsuoka, K.~Mayer, M.~Mills, S.~A.
  Moses, B.~Neyenhuis, J.~Pino, P.~Siegfried, R.~P. Stutz, J.~Walker, and
  D.~Hayes, ``High-fidelity teleportation of a logical qubit using transversal
  gates and lattice surgery,'' \emph{Science}, vol. 385, no. 6715, pp.
  1327--1331, 2024.

\bibitem{Lavasani2026}
A.~Lavasani, A.~P. Reed, J.~M. Dreiling \emph{et~al.}, ``Quantum error
  correction well below the color code threshold,'' arXiv:2610.24077, 2026.

\bibitem{Reichardt2024}
B.~W. Reichardt, A.~Paetznick, D.~Aasen, V.~Akshay, S.~Choi, C.~Derby,
  S.~Dolev, A.~Escande, M.~Foss-Feig, H.~Jiang, G.~D. Kahanamoku-Meyer,
  A.~Keesling, R.~King, K.~Krolikowski, H.~Kwon, S.~H. Li, M.~D. Lukin,
  N.~Maskara, M.~Otten, H.~Pichler, M.~Saffman, R.~Samajdar, Y.~Shi, M.~C.
  Tran, M.~Vasmer, S.-T. Wang, and H.~Zhou, ``Fault-tolerant quantum
  computation with a neutral atom processor,'' arXiv:2411.11822, 2024.

\bibitem{Bluvstein2025}
D.~Bluvstein, A.~A. Geim, S.~H. Li \emph{et~al.}, ``A fault-tolerant
  neutral-atom architecture for universal quantum computation,'' \emph{Nature},
  vol. 649, no. 8095, pp. 39--46, 2025.

\bibitem{Lacroix2025}
N.~Lacroix, A.~Bourassa, F.~J.~H. Heras \emph{et~al.}, ``Scaling and logic in
  the colour code on a superconducting quantum processor,'' \emph{Nature}, vol.
  645, no. 8081, pp. 614--619, 2025.

\bibitem{Lin2026}
W.~Lin, S.~Guo, Y.~Ma, Z.~Yi \emph{et~al.}, ``Surface code logical operations
  on a superconducting quantum processor,'' arXiv:2607.01473, 2026.

\bibitem{Knill2005}
E.~Knill, ``Quantum computing with realistically noisy devices,''
  \emph{Nature}, vol. 434, no. 7029, pp. 39--44, 2005.

\bibitem{Gottesman1998}
D.~Gottesman, ``The heisenberg representation of quantum computers,''
  arXiv:quant-ph/9807006, 1998.

\bibitem{Aaronson2004}
S.~Aaronson and D.~Gottesman, ``Improved simulation of stabilizer circuits,''
  \emph{Physical Review A}, vol.~70, no.~5, p. 052328, 2004.

\bibitem{BravyiKitaev2005}
S.~Bravyi and A.~Kitaev, ``Universal quantum computation with ideal clifford
  gates and noisy ancillas,'' \emph{Physical Review A}, vol.~71, no.~2, p.
  022316, 2005.

\bibitem{kurman2026shor}
Y.~Kurman, L.~Ella, N.~Halay, O.~Wertheim, and Y.~Cohen, ``Controller-decoder
  system requirements derived by implementing shor's algorithm with surface
  code,'' \emph{Quantum}, vol.~10, p. 2170, 2026.

\bibitem{Li2015}
Y.~Li, ``A magic state's fidelity can be superior to the operations that
  created it,'' \emph{New Journal of Physics}, vol.~17, no.~2, p. 023037, 2015.

\bibitem{gidney2023hook}
C.~Gidney, ``Cleaner magic states with hook injection,'' arXiv:2302.12292,
  2023.

\bibitem{GidneyShuttyJones2024}
C.~Gidney, N.~Shutty, and C.~Jones, ``Magic state cultivation: growing {T}
  states as cheap as {CNOT} gates,'' arXiv:2409.17595, 2024.

\bibitem{PaetznickSvore2014}
A.~Paetznick and K.~M. Svore, ``Repeat-until-success: Non-deterministic
  decomposition of single-qubit unitaries,'' \emph{Quantum Information and
  Computation}, vol.~14, no. 15--16, pp. 1277--1301, 2014.

\bibitem{Brown2023}
N.~C. Brown, J.~P. Campora~III, C.~Granade, B.~Heim, S.~Wernli,
  C.~Ryan-Anderson, D.~Lucchetti, A.~Paetznick, M.~Roetteler, K.~Svore, and
  A.~Chernoguzov, ``Advances in compilation for quantum hardware -- {A}
  demonstration of magic state distillation and repeat-until-success
  protocols,'' arXiv:2310.12106, 2023.

\bibitem{Akahoshi2024}
Y.~Akahoshi, K.~Maruyama, H.~Oshima, S.~Sato, and K.~Fujii, ``Partially
  fault-tolerant quantum computing architecture with error-corrected clifford
  gates and space-time efficient analog rotations,'' \emph{PRX Quantum},
  vol.~5, no.~1, p. 010337, 2024.

\bibitem{GottesmanChuang1999}
D.~Gottesman and I.~L. Chuang, ``Demonstrating the viability of universal
  quantum computation using teleportation and single-qubit operations,''
  \emph{Nature}, vol. 402, no. 6760, pp. 390--393, 1999.

\bibitem{Litinski2019}
D.~Litinski, ``A game of surface codes: Large-scale quantum computing with
  lattice surgery,'' \emph{Quantum}, vol.~3, p. 128, 2019.

\bibitem{Ella2023}
L.~Ella, L.~Leandro, O.~Wertheim, Y.~Romach, L.~Schlipf, R.~Szmuk, Y.~Knol,
  N.~Ofek, I.~Sivan, and Y.~Cohen, ``Quantum-classical processing and
  benchmarking at the pulse-level,'' arXiv:2303.03816, 2023.

\bibitem{NVQLink2025}
S.~A. Caldwell, M.~Khazraee, E.~Agostini, T.~Lassiter, C.~Simpson, O.~Kahalon,
  M.~Kanuri, J.-S. Kim, S.~Stanwyck, M.~Li, J.~Olle, C.~Chamberland, B.~Howe,
  B.~Schmitt, J.~G. Lietz, A.~McCaskey, J.~Ye, A.~Li, A.~B. Magann, C.~I.
  Ostrove, K.~Rudinger, R.~Blume-Kohout, K.~Young, N.~E. Miller, Y.~Xu,
  G.~Huang, I.~Siddiqi, J.~Lange, C.~Zimmer, and T.~Humble, ``Platform
  architecture for tight coupling of high-performance computing with quantum
  processors,'' arXiv:2510.25213, 2025.

\bibitem{Caune2026}
L.~Caune, L.~Skoric, N.~S. Blunt, A.~Ruban, J.~McDaniel, J.~A. Valery,
  B.~Barber, K.~M. Barnes, T.~Bialas, O.~Bugdayci, E.~T. Campbell, N.~I.
  Gillespie, K.~Johar, R.~Rajan, A.~W. Richardson, C.~Topal, M.~L. Turner, and
  A.~B. Ziad, ``Demonstrating real-time and low-latency quantum error
  correction with superconducting qubits,'' \emph{Nature Communications},
  vol.~17, p. 7383, 2026.

\bibitem{Yang2026}
X.~Yang, X.~Sun, Z.~Wu, J.~Zhang, J.~Jiang, X.~Linpeng, Y.~Zhou, J.~Chu,
  J.~Niu, Y.~Zhong, S.~Liu, and D.~Yu, ``Real-time surface-code error
  correction using an fpga-based neural-network decoder,'' arXiv:2605.04892,
  2026.

\bibitem{RyanAnderson2021}
C.~Ryan-Anderson, J.~G. Bohnet, K.~Lee, D.~Gresh, A.~Hankin, J.~P. Gaebler
  \emph{et~al.}, ``Realization of real-time fault-tolerant quantum error
  correction,'' \emph{Phys. Rev. X}, vol.~11, p. 041058, 2021.

\bibitem{kurman2025benchmarking}
Y.~Kurman, L.~Ella, R.~Szmuk, O.~Wertheim, B.~Dorschner, S.~Stanwyck, and
  Y.~Cohen, ``Benchmarking the ability of a controller to execute quantum error
  corrected non-clifford circuits,'' \emph{IEEE Transactions on Quantum
  Engineering}, vol.~6, pp. 1--14, 2025.

\bibitem{Higgott2025}
O.~Higgott and C.~Gidney, ``Sparse blossom: correcting a million errors per
  core second with minimum-weight matching,'' \emph{Quantum}, vol.~9, p. 1600,
  2025.

\bibitem{DelfosseNickerson2021}
N.~Delfosse and N.~H. Nickerson, ``Almost-linear time decoding algorithm for
  topological codes,'' \emph{Quantum}, vol.~5, p. 595, 2021.

\bibitem{Bausch2024}
J.~Bausch, A.~W. Senior, F.~J.~H. Heras, T.~Edlich, A.~Davies, M.~Newman,
  C.~Jones, K.~Satzinger, M.~Y. Niu, S.~Blackwell, D.~Volz, G.~Pantaleoni,
  O.~Higgott, S.~Gray, F.~Sherry, J.~Bloomfield, A.~Morvan, B.~Foxen, H.~Neven,
  R.~Acharya, S.~Boixo, K.~Chou, J.~Cogan, A.~Dunsworth, D.~Eppens, Z.~Jiang,
  J.~Kelly, E.~Lucero, X.~Mi, M.~Mohseni, C.~Quintana, P.~Roushan, N.~Rubin,
  V.~Smelyanskiy, P.~Tsai, T.~C. White, and E.~T. Campbell, ``Learning
  high-accuracy error decoding for quantum processors,'' \emph{Nature}, vol.
  635, no. 8040, pp. 834--840, 2024.

\bibitem{Chamberland2026}
C.~Chamberland, J.~Olle, M.~Li, S.~Thornton, and I.~Baratta, ``Fast and
  accurate {AI}-based pre-decoders for surface codes,'' arXiv:2604.12841, 2026.

\bibitem{Skoric2023}
L.~Skoric, D.~E. Browne, K.~M. Barnes, N.~I. Gillespie, and E.~T. Campbell,
  ``Parallel window decoding enables scalable fault tolerant quantum
  computation,'' \emph{Nature Communications}, vol.~14, p. 7040, 2023.

\bibitem{Delfosse2020}
N.~Delfosse, ``Hierarchical decoding to reduce hardware requirements for
  quantum computing,'' arXiv:2001.11427, 2020.

\bibitem{wu2024lego}
Y.~Wu, N.~Liyanage, and L.~Zhong, ``Lego: Qec decoding system architecture for
  dynamic circuits,'' \emph{arXiv preprint arXiv:2410.03073}, 2024.

\bibitem{CUDAQQEC}
\BIBentryALTinterwordspacing
{NVIDIA Corporation, CUDA-Q QEC Development Team}, ``{CUDA-Q QEC},'' Software
  library, 2026. [Online]. Available: \url{https://github.com/NVIDIA/cudaq-qec}
\BIBentrySTDinterwordspacing

\bibitem{Barber2025}
B.~Barber, K.~M. Barnes, T.~Bialas, O.~Bu{\u g}dayc{\i}, E.~T. Campbell, N.~I.
  Gillespie, K.~Johar, R.~Rajan, A.~W. Richardson, L.~Skoric, C.~Topal, M.~L.
  Turner, and A.~B. Ziad, ``A real-time, scalable, fast and resource-efficient
  decoder for a quantum computer,'' \emph{Nature Electronics}, vol.~8, no.~1,
  pp. 84--91, 2025.

\bibitem{Wu2025Micro}
Y.~Wu, N.~Liyanage, and L.~Zhong, ``Micro blossom: Accelerated minimum-weight
  perfect matching decoding for quantum error correction,'' in
  \emph{Proceedings of the 30th ACM International Conference on Architectural
  Support for Programming Languages and Operating Systems, Volume 2 (ASPLOS
  '25)}.\hskip 1em plus 0.5em minus 0.4em\relax ACM, 2025, pp. 639--654.

\bibitem{GriffithsNiu1996}
R.~B. Griffiths and C.-S. Niu, ``Semiclassical {F}ourier transform for quantum
  computation,'' \emph{Phys. Rev. Lett.}, vol.~76, pp. 3228--3231, 1996.

\bibitem{Postler2022}
L.~Postler, S.~Heu{\ss}en, I.~Pogorelov, M.~Rispler, T.~Feldker, M.~Meth, C.~D.
  Marciniak, R.~Stricker, M.~Ringbauer, R.~Blatt, P.~Schindler, M.~M{\"u}ller,
  and T.~Monz, ``Demonstration of fault-tolerant universal quantum gate
  operations,'' \emph{Nature}, vol. 605, no. 7911, pp. 675--680, 2022.

\bibitem{Ye2023}
Y.~Ye, H.-L. Huang, Y.~Zhao, S.~Wu, H.~Wang, X.~Guo, Y.~Liu, H.~Wang, F.~Li,
  H.~Fan, X.~Zhu, C.-Y. Lu, and J.-W. Pan, ``Logical magic state preparation
  with fidelity beyond the distillation threshold on a superconducting quantum
  processor,'' \emph{Physical Review Letters}, vol. 131, no.~21, p. 210603,
  2023.

\bibitem{Bluvstein2024}
D.~Bluvstein, S.~J. Evered, A.~A. Geim, P.~Corboz, T.~M. Fromhold, H.~Jiang,
  V.~Kaushal, S.~H. Li, T.~Manovitz, A.~Mathew, A.~Maksymov, R.~K. Naik,
  M.~Petersen, R.~Samajdar, G.~Semeghini, S.~Wang, S.~Ebadi, A.~Keesling,
  Y.~Sakurai, R.~Verresen, A.~Vishwanath, and M.~D. Lukin, ``Logical quantum
  processor based on reconfigurable atom arrays,'' \emph{Nature}, vol. 626, no.
  7997, pp. 58--65, 2024.

\bibitem{Dasu2025}
S.~Dasu, S.~Burton, K.~Mayer, J.~Bohnet, N.~C. Brown, D.~Hayes, I.~H. Kim,
  B.~Neyenhuis, and J.~M. Pino, ``Breaking even with magic: Demonstration of a
  high-fidelity logical non-clifford gate,'' arXiv:2506.14688, 2025.

\bibitem{Daguerre2025}
L.~Daguerre, R.~Blume-Kohout, N.~C. Brown, D.~Hayes, and I.~H. Kim,
  ``Experimental demonstration of high-fidelity logical magic states from code
  switching,'' \emph{Physical Review X}, 2025, arXiv:2506.14169.

\bibitem{Rodriguez2025}
P.~S. Rodriguez, J.~M. Robinson, P.~N. Jepsen, B.~DeMarco, S.~Choi, K.~Singh,
  M.~Foss-Feig, D.~I. Schuster, L.~Jiang, X.~Hu, M.~Kimchi-Schwartz,
  P.~Niroula, J.~Dressel, and J.~P. Covey, ``Experimental demonstration of
  logical magic state distillation,'' \emph{Nature}, vol. 645, no. 8081, pp.
  620--625, 2025.

\bibitem{gidney2021stim}
C.~Gidney, ``Stim: a fast stabilizer circuit simulator,'' \emph{Quantum},
  vol.~5, p. 497, 2021.

\bibitem{qiskit2024}
A.~Javadi-Abhari, M.~Treinish, K.~Krsulich, C.~J. Wood, J.~Lishman, J.~Gacon,
  S.~Martiel, P.~D. Nation, L.~S. Bishop, A.~W. Cross, B.~R. Johnson, and J.~M.
  Gambetta, ``Quantum computing with qiskit,'' arXiv:2405.08810, 2024.

\bibitem{CUDAQRealtime2026}
\BIBentryALTinterwordspacing
{NVIDIA Corporation}, ``Introducing cudaq-realtime for programming the logical
  {QPU},'' NVIDIA CUDA-Q blog, Mar. 2026. [Online]. Available:
  \url{https://nvidia.github.io/cuda-quantum/blogs/blog/2026/03/16/launching-cudaq-realtime/}
\BIBentrySTDinterwordspacing

\bibitem{NVIDIA2026DecodingServer}
\BIBentryALTinterwordspacing
C.~Ketcham, B.~Howe, and S.~Caldwell, ``{QEC} decoding comes online with the
  {CUDA-Q QEC} decoding server,'' NVIDIA CUDA-Q blog, Nov. 2026. [Online].
  Available:
  \url{https://nvidia.github.io/cuda-quantum/blogs/blog/2026/11/16/cudaq-qec-decoding-server/}
\BIBentrySTDinterwordspacing

\bibitem{QM2026CudaqQEC}
\BIBentryALTinterwordspacing
{Quantum Machines}, ``Real-time {QEC} decoding on the {OPX1000} with {NVIDIA
  CUDA-Q},'' Press release, Nov. 2026. [Online]. Available:
  \url{https://www.quantum-machines.co/press-release/real-time-qec-decoding-opx1000-nvidia-cuda-q/}
\BIBentrySTDinterwordspacing

\bibitem{Kelly2018}
J.~Kelly, P.~O'Malley, M.~Neeley, H.~Neven, and J.~M. Martinis, ``Physical
  qubit calibration on a directed acyclic graph,'' arXiv:1803.03226, 2018.

\bibitem{Berritta2024}
F.~Berritta, T.~Rasmussen, J.~A. Krzywda, J.~van~der Heijden, F.~Fedele,
  S.~Fallahi, G.~C. Gardner, M.~J. Manfra, E.~van Nieuwenburg, J.~Danon,
  A.~Chatterjee, and F.~Kuemmeth, ``Real-time two-axis control of a spin
  qubit,'' \emph{Nat. Commun.}, vol.~15, p. 1676, 2024.

\bibitem{Siegel2023}
A.~Siegel, A.~Strikis, T.~Flatters, and S.~Benjamin, ``Adaptive surface code
  for quantum error correction in the presence of temporary or permanent
  defects,'' \emph{Quantum}, vol.~7, p. 1065, 2023.

\bibitem{Sivak2023}
V.~V. Sivak, A.~Eickbusch, B.~Royer, S.~Singh, E.~Ganahl, I.~Tsioutsios,
  K.~Noh, T.~Hazra, A.~Bargerbos, A.~Grimm, D.~I. Schuster, S.~M. Girvin,
  L.~Jiang, and M.~H. Devoret, ``Real-time quantum error correction beyond
  break-even,'' \emph{Nature}, vol. 616, no. 7955, pp. 50--55, 2023.

\bibitem{Sivak2026}
V.~Sivak, A.~Morvan, M.~Broughton, R.~G. Corti{\~n}as, J.~Bausch, A.~W. Senior,
  M.~Neeley, A.~Eickbusch, N.~Shutty, L.~Aghababaie~Beni, J.~S. Spencer,
  F.~J.~H. Heras, T.~Edlich \emph{et~al.}, ``Reinforcement learning control of
  quantum error correction,'' \emph{Nature}, 2026,
  doi:10.1038/s41586-026-10759-2.

\bibitem{Cain2024}
M.~Cain, C.~Zhao, H.~Zhou, N.~Meister, J.~P. Bonilla~Ataides, A.~Jaffe,
  D.~Bluvstein, and M.~D. Lukin, ``Correlated decoding of logical algorithms
  with transversal gates,'' arXiv:2403.03272, 2024.

\bibitem{Zhou2024}
H.~Zhou, C.~Zhao, M.~Cain, D.~Bluvstein, N.~Maskara, C.~Duckering, H.-Y. Hu,
  S.-T. Wang, A.~Kubica, and M.~D. Lukin, ``Low-overhead transversal fault
  tolerance for universal quantum computation,'' arXiv:2406.17653, 2024.

\bibitem{Bravyi2014}
S.~Bravyi, M.~Suchara, and A.~Vargo, ``Efficient algorithms for maximum
  likelihood decoding in the surface code,'' \emph{Phys. Rev. A}, vol.~90, p.
  032326, 2014.

\bibitem{Bravyi2019}
S.~Bravyi, D.~Browne, P.~Calpin, E.~Campbell, D.~Gosset, and M.~Howard,
  ``Simulation of quantum circuits by low-rank stabilizer decompositions,''
  \emph{Quantum}, vol.~3, p. 181, 2019.

\bibitem{Takada2026}
Y.~Takada, S.~D. Bartlett, and D.~J. Williamson, ``Exact efficient simulation
  of noisy logical magic states using clifford stabilizers,'' arXiv:2609.16929,
  2026.

\bibitem{Chase2026}
B.~A. Chase and F.~Labib, ``Clifft: Fast exact simulation of near-clifford
  quantum circuits,'' arXiv:2604.27058, 2026.

\bibitem{Besedin2026}
I.~Besedin, M.~Kerschbaum \emph{et~al.}, ``Lattice surgery realized on two
  distance-three repetition codes with superconducting qubits,'' \emph{Nature
  Physics}, 2026, doi:10.1038/s41567-025-03090-6.

\bibitem{Harper2026}
R.~Harper, X.~C. Kolesnikow, C.~K. McLauchlan, G.~M. Nixon, S.~D. Bartlett, and
  B.~J. Brown, ``Entangled logical qubits on a superconducting quantum
  processor,'' arXiv:2610.32347, 2026.

\bibitem{Hofele2026}
L.~Hofele, Y.~Song, {\'A}.~M{\'a}rton, I.~Hesner, I.~Besedin, J.~Ekert,
  J.~Trebst, F.~Swiadek, F.~Henrich, D.~Colao~Zan{\'u}z, M.~Bahrami~Panah,
  L.~B{\"o}deker, N.~Gialouris, C.~D. Hagen, M.~Pechal, J.~C. Besse,
  M.~M{\"u}ller, C.~Hellings, and A.~Wallraff, ``Teleportation of logical
  qubits using lattice surgery with superconducting circuits,''
  arXiv:2611.23165, 2026.

\bibitem{QM2026NVQLinkGuide}
\BIBentryALTinterwordspacing
{Quantum Machines}, ``{NVQLink} and {CUDA-Q} guide,'' Quantum Machines
  documentation, version 1.4.1, 2026. [Online]. Available:
  \url{https://docs.quantum-machines.co/1.4.1/docs/Guides/NVQLink_CUDAQ_Guide/}
\BIBentrySTDinterwordspacing

\end{thebibliography}

\appendices

\setcounter{figure}{0}
\renewcommand{\thefigure}{A\arabic{figure}}

\section{Sample and Decoder Generation}
\label{app:simulation}

\begin{figure*}[t]
    \centering
    \includegraphics[width=\textwidth]{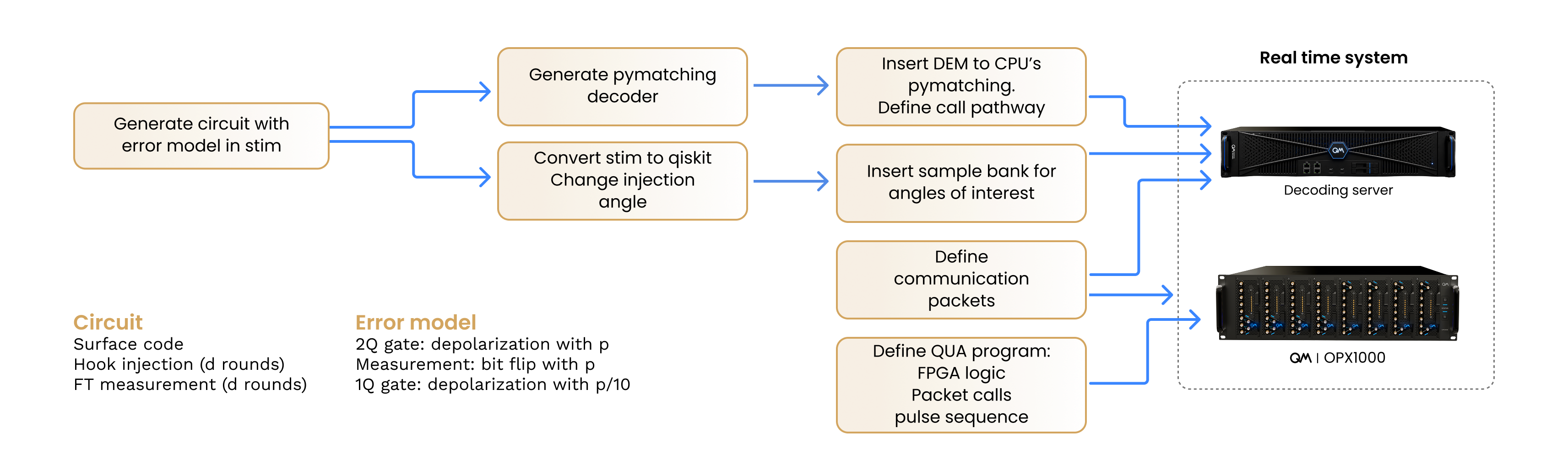}
    \caption{Pre-run compilation pipeline. 
    The logical circuit and noise model, defined once in Stim, feed two independent preparation paths.
    The first generates a detector error model, from which a PyMatching decoding graph is constructed and compiled into the C++ decoder running on the server CPU.
    The second converts the circuit to Qiskit, substitutes the required injection angles, and generates representative noisy measurement samples for real-time playback during experiments, using Qiskit Aer statevector simulation for non-Clifford angles and Stim for Clifford ones.
    The preparation stage includes the definition of the communication packets and the QUA control program deployed to the OPX1000.
    The QUA program defines both the pulse sequence and the FPGA control logic, including loops, conditional branching, and the embedded decoder.}
    \label{fig:appendix1}
\end{figure*}

Figure~\ref{fig:appendix1} summarizes the two downstream paths originating from the Stim circuit. 
The logical circuit and noise model are both specified in Stim~\cite{gidney2021stim}. 
The circuit implements a rotated distance-3 surface code consisting of a Clifford hook-injection protocol~\cite{gidney2023hook} for a $\pi/2$ state, executed over $d$ stabilizer rounds (Appendix~\ref{app:gate-sequence}), followed by an additional $d$ rounds implementing a fault-tolerant data-qubit measurement. The noise model applies a two-qubit depolarizing channel with rate $p$ after every two-qubit gate, a measurement bit-flip error with rate $p$ before every measurement, and a single-qubit depolarizing channel with rate $p/10$ after every single-qubit gate. 
We consider physical error rates of $p=0.1\%$ and $p=0.3\%$, chosen to be representative of two-qubit gate and readout fidelities.

To generate complete non-Clifford circuits for arbitrary injection angles, the Stim circuit, including its noise processes, is converted into a Qiskit circuit. 
We generate 10{,}000 samples for each of the seven angle variants required by the qubit-efficient QPE circuit of Fig.~\ref{fig:1}(b) ($4\theta$, $2\theta$, $\theta$, $2\theta-\pi/2$, $\theta-\pi/2$, $\theta-\pi/4$, and $\theta-3\pi/4$ for $N=3$), and for each studied physical error rate.
Non-Clifford injection angles are sampled with Qiskit Aer's statevector simulator, while Clifford angles are sampled directly with Stim.
These samples are stored on the decoding server and streamed to the OPX1000 during execution (Fig.~\ref{fig:runtime}), where they serve as a replacement for live qubit measurement outcomes.

For decoding, we use the PyMatching decoder~\cite{Higgott2025} to construct a minimum-weight perfect-matching graph from the detector error model generated by Stim. 
Notably, the same decoding graph is used for all injection angles, as the injected state does not affect the fault-tolerant measurement stage. 
A single injection angle is therefore sufficient to characterize the circuit's detector structure and error propagation relevant to decoding.
Rather than defining a logical observable within Stim, we construct a lookup table that maps each matching-graph edge to the corresponding data-qubit correction.
The resulting correction vector is XORed with the measured data-qubit outcomes, after which the logical measurement outcome is determined by majority voting across all stabilizer-equivalent logical observables.
We validated this procedure against a standard surface-code memory experiment and found exact agreement with the conventional observable-based decoding flow.

\section{Angle-Injection Gate Sequence}
\label{app:gate-sequence}

\begin{figure*}[t]
    \centering
    \includegraphics[width=\textwidth]{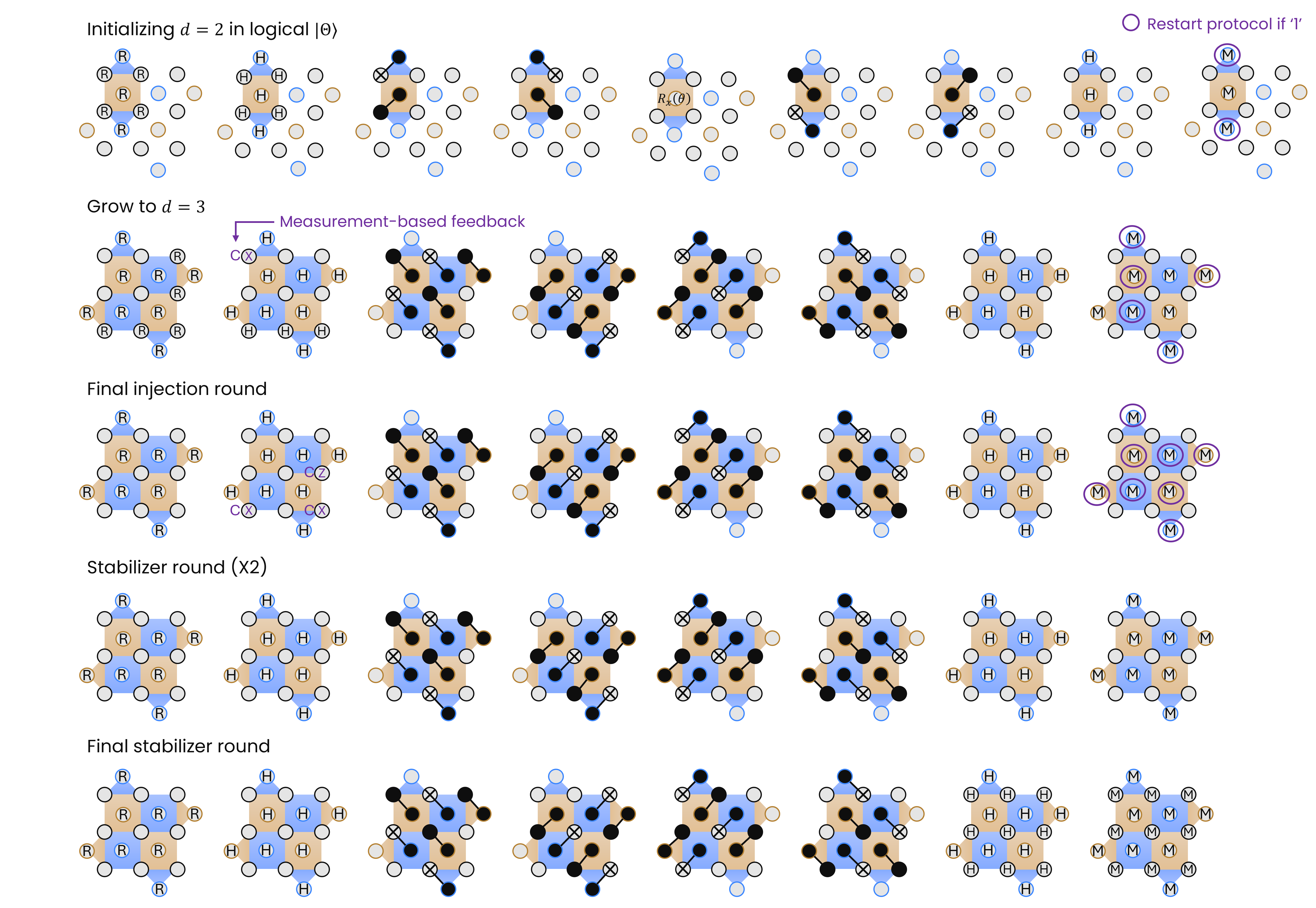}
    \caption{Gate sequence of a single angle-injection subcircuit followed by a fault-tolerant logical $X$-basis measurement.
    Each row is one syndrome-extraction round, shown step by step from left to right: reset (R), Hadamard (H), two-qubit gates (filled circles connected to a filled circle denote CZ, to $\oplus$ a CNOT), and measurement (M).
    Orange and blue plaquettes mark $Z$- and $X$-type checks, respectively.
    A $d=2$ patch is initialized in the logical state $|\theta_n\rangle$ through the $R_x(\theta_n)$ rotation on the central ancilla, grown to $d=3$, and completed by a final injection round.
    Encircled measurements are deterministic and restart the protocol if any reads `1'.
    Purple C-X and C-Z gates are measurement-based Pauli corrections conditioned on the random (non-encircled) outcomes of the preceding round.
    Three stabilizer rounds and a transversal data-qubit readout complete the fault-tolerant logical measurement.}
    \label{fig:gate_sequence}
\end{figure*}

Figure~\ref{fig:gate_sequence} shows the complete physical gate sequence of a single QPE subcircuit, executed on one rotated distance-3 surface-code patch of nine data qubits and eight ancillary qubits.
The injection starts from a distance-2 patch: four data qubits are prepared in $|+\rangle$ and coupled to the central ancilla by CZ gates, with the rotation $R_x(\theta_n)$ applied to that ancilla between its first and second pair of couplings.
The central ancilla is then measured in the $X$ basis together with the two weight-$2$ $X$-type checks of the $d=2$ patch.
The patch is then grown to $d=3$ in a single syndrome-extraction round, followed by a final injection round in which all eight checks are measured.

Measurements encircled in purple are deterministic in the absence of errors, so a `1' outcome in any of them signals an error and restarts the protocol.
Over the three injection rounds these comprise 15 deterministic checks (9 $X$-type and 6 $Z$-type), and an attempt is accepted only if all of them read $0$; otherwise it is repeated.
The remaining measurements, namely the central injection ancilla and the three checks of the grown patch whose first outcome is not fixed, are by construction equally likely to yield $0$ or $1$ and carry no error information.
Their outcomes are absorbed by measurement-based Pauli corrections (purple C-X and C-Z in the growth and final injection rounds), which we applied within the simulated circuit to obtain a correctly initialized logical state.
Two further stabilizer rounds and a final round, ending with a transversal $X$-basis readout of the data qubits, implement the fault-tolerant logical measurement; the $X$-check outcomes of these last three rounds and the nine data-qubit bits form the 21-bit word passed to the decoder (Appendix~\ref{app:decoder}).
We note that the $Z$-type acceptance checks were applied at sampling time, so only $X$-check and data-qubit bits are stored in the sample banks and streamed to the controller, which evaluates the remaining acceptance condition in real time.

\section{Decoder Implementations}
\label{app:decoder}

The demonstration uses three independently implemented decoders running on two hardware platforms and in different programming environments: an MWPM and a LUT decoder on the decoding server (the latter described in Appendix~\ref{app:cpp-lut}), and an embedded decoder on the controller, with the decoder path selected on a circuit-by-circuit basis according to the branching logic described in Section~\ref{sec:decoders}.

The server MWPM decoder uses the C++ implementation of PyMatching running on the server CPU.
At startup, it loads a fixed set of files describing the decoding graph: a detector error model, a map from each of the 21 packed measurement bits to the detectors in which it participates, and a lookup table mapping matching-graph edges to the corresponding data-qubit corrections.
Given a 21-bit measurement word, the decoder reconstructs the detector values and invokes PyMatching's minimum-weight perfect-matching solver only if at least one detector is triggered.
The resulting matched edges are translated into data-qubit corrections using the edge-to-data-qubit lookup table.
These corrections are applied to the row parities of the nine measured data qubits, and the logical measurement outcome is determined by majority voting across the three corrected rows.
This computation corresponds to the ``C++ MWPM decode'' component shown in Fig.~\ref{fig:external_latency}, where the remaining latency reported in that figure arises from packet reception, software dispatch, and transmission of the response over the packet stream.

The embedded decoder is implemented as a short block of QUA control flow executed on the OPX1000 real-time processor and is reached only when the shot's routing flag selects the internal path.
Its input is the same 21-bit measurement word used by the server decoder; however, the first 12 bits are guaranteed to be zero, leaving only the nine data-qubit measurement bits to be processed.
To minimize latency, the entire decoding procedure is implemented using bitwise XOR and shift operations, which are executed efficiently in QUA.
The decoder first constructs the syndrome values from the data-qubit measurements, then maps each syndrome to the corresponding data-qubit correction, and finally determines the logical measurement outcome.

\section{Full-Input Lookup-Table Decoding on the Classical Host}
\label{app:cpp-lut}

\begin{figure*}[t]
    \centering
    \includegraphics[width=\textwidth]{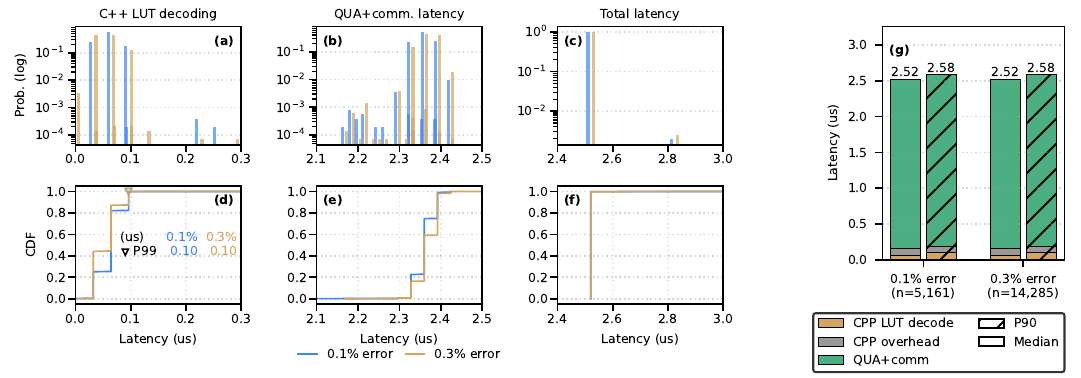}
    \caption{Latency distributions of the external decoding path with a LUT decoder on the server CPU, in the same format as Fig.~\ref{fig:external_latency}.
    (a)--(c) probability distributions of the C++ LUT decoding time, the QUA-and-communication latency, and the total latency; (d)--(f) the corresponding cumulative distributions;
    (g) latency budget (median and P90) over $n=5{,}161$ ($p=0.1\%$) and $n=14{,}285$ ($p=0.3\%$) events.}
    \label{fig:external_latency_lut}
\end{figure*}

To verify the ability of the control system to choose a decoding path in real time, we implemented a full-input LUT decoder on the server CPU.
Bits 0--20 hold the decoder input $w_0$
(twelve $X$-stabilizer outcomes from three rounds, then nine data-qubit
outcomes), and bit 21 selects the host decoder: MWPM (PyMatching) or a
full-input LUT. On the LUT path the logical outcome is a single
memory read, with no matching or memory allocation. 
The table stores the MWPM outcome for
every possible input, $T[w_0] = \ell_{\mathrm{MWPM}}(w_0)$ for all $2^{21}$
values. It is generated offline with the host decoder's detector error model,
detector and edge maps, and 256-level weight discretization. Since the matcher
sees only 16 parities of $w_0$, each of the $2^{16}$ syndromes is matched once
to obtain which data-qubit rows the correction flips, and each entry is the
majority of the three corrected row parities. The table agrees with the C++
MWPM decoder on all $2^{21}$ inputs and is re-checked against it at startup.
This decoder is packed into $32{,}768$ 64-bit words
(256\,KiB), and is compiled into the binary as a constant array. The lookup
takes about 1\,ns. The measured per-decode time (shown in Fig.~\ref{fig:external_latency_lut}) on the host, with median 64\,ns
and 99th percentile 96\,ns, is limited by
the host clock's 32\,ns resolution. In a hardware run at $\theta=\pi/4$ and
0.3\% physical error, the LUT reproduced the offline MWPM histogram exactly,
with a logical error of $(0.40\pm0.04)\%$ per subcircuit.

\section{Phase Estimation from the Logical Histogram}
\label{app:phase-estimation}

\begin{figure*}[t]
    \centering
    \includegraphics[width=\textwidth]{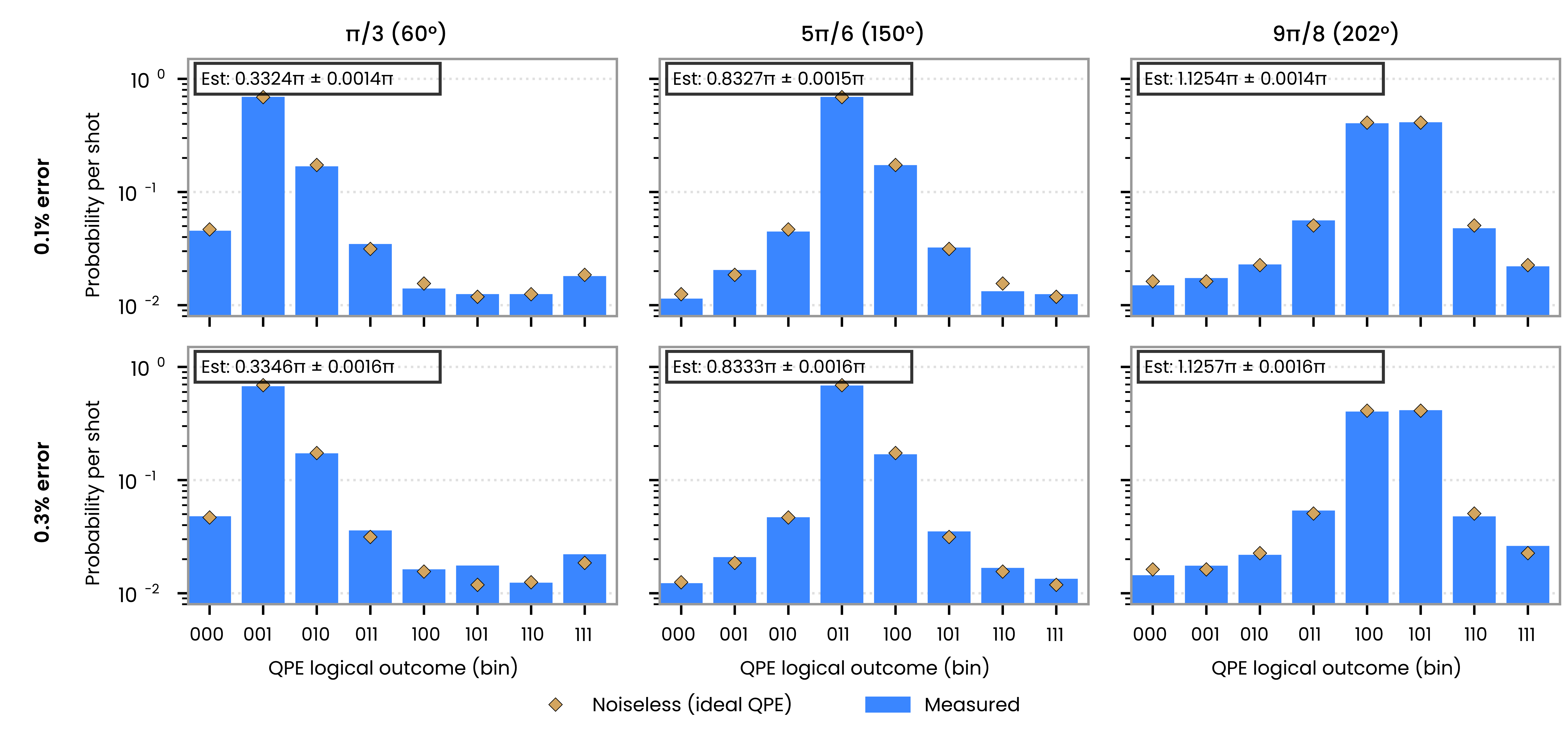}
    \caption{Logical QPE outcome histograms, over 10{,}000 shots each, for three input angles ($\pi/3$, $5\pi/6$, $9\pi/8$) and two physical error rates ($p=0.1\%$, top; $p=0.3\%$, bottom). Each panel reports the maximum-likelihood angle estimate with its $2\sigma$ uncertainty (Appendix~\ref{app:phase-estimation}) and the number of shots for which all abort-and-retry $X$-checks passed on the first attempt ($Z$-check failures were discarded in software to keep a sufficient number of shots for the histogram).}
    \label{fig:logical_histogram}
\end{figure*}

Given a logical histogram with $K$ bins and counts $\vec{c} = (c_0, \ldots, c_{K-1})$, totaling $C_{\mathrm{tot}} = \sum_k c_k$ shots, the probability of the observed histogram given the injected angle $\theta$ follows a multinomial distribution,
\begin{equation}
    P(\vec{c}\,|\,\theta) = \frac{C_{\mathrm{tot}}!}{\prod_k c_k!} \prod_k p_k(\theta)^{c_k},
\end{equation}
where $p_k(\theta)$ is the ideal probability of measuring bin $k$ for a given $\theta$.
Writing the normalized angle as $\phi = (\theta \bmod 2\pi)/2\pi$ and $x_k = \phi - k/K$, this probability is given by the Dirichlet kernel
\begin{equation}
    p_k(\theta) = \left( \frac{\sin(K \pi x_k)}{K \sin(\pi x_k)} \right)^{2},
\end{equation}
where $K = 2^{N}$ is the number of histogram bins and $N$ is the number of subcircuits (equivalently, logical iterations).
The maximum-likelihood estimate $\hat\theta$ is found by minimizing the negative log-likelihood (dropping constant terms),
\begin{equation}
    \mathrm{NLL}(\theta) = -\sum_k c_k \log\big(p_k(\theta)\big), \qquad
    \hat\theta = \operatorname*{arg\,min}_{\theta \in [0,2\pi)} \mathrm{NLL}(\theta),
\end{equation}
evaluated numerically over a grid of one million points spanning $\theta \in [0,2\pi)$.
The reported uncertainty is the half-width of the likelihood, obtained by finding $\theta_l < \hat\theta < \theta_h$ such that $\mathrm{NLL}(\theta_l) = \mathrm{NLL}(\theta_h) = \mathrm{NLL}(\hat\theta) + \tfrac{1}{2}$, giving $\sigma = (\theta_h - \theta_l)/2$, the half-width used to construct the uncertainty intervals reported in Fig.~\ref{fig:logical_histogram}.

\section{Representative Code Listings}
\label{app:code}

The listings below are excerpts (trimmed for length) from the program used in this demonstration.

\subsection{Decoding-Dependent Feed-Forward Angle}

A direct QUA implementation of Eq.~\eqref{eq:theta_n}. 
The angle, in units of $\pi$, is computed from the logical values decoded earlier in the shot and sets the amplitude of the injection pulse. 
The \texttt{pow2\_qua} helper evaluates $2^{\mathrm{exp}}$ by branching over the few exponents that occur for $N=3$.

\begin{lstlisting}[language=Python, basicstyle=\ttfamily\small, breaklines=true]
def angle_update_qua(secret_angle, logical_vals, ...):
    assign(frac_var, 0)
    with for_(k, 0, k < n, k + 1):
        pow2_qua(k - n, pow_val)
        assign(frac_var, frac_var + pow_val*logical_vals[k_var])
    pow2_qua(N - n - 1, pow_val)
    assign(angle, secret_angle * pow_val - frac_var)
    return angle
# ... in the first injection round:
play("rx_pulse" * amp(angle), "rx_signal")
\end{lstlisting}

\subsection{Abort-and-Retry Angle Injection}

Each attempt plays up to $d$ injection rounds.
A nonzero syndrome in any round stops the attempt at once and starts the next one, which gives the restart visible in Fig.~\ref{fig:scope} (right).

\begin{lstlisting}[language=Python, basicstyle=\ttfamily\small, breaklines=true]
with for_(attempt, 0, attempt < K_MAX_TRIES, attempt+1):
    with if_(success == False):
        assign(go_to_next_round, True)
        play("circuit_start_pulse") #gold
        with for_(round_idx, 0, round_idx < d, round_idx+1):
            with if_(go_to_next_round):
                # ... injection pulses ...
                play("meas_pulse")
                with if_(_chunk > 0): # meas bits
                    assign(go_to_next_round, False)
        with if_(go_to_next_round & (round_idx == d)):
            assign(success, True)
            assign(winning_attempt, attempt)
\end{lstlisting}

\subsection{Measurement-Dependent Decoder Choice}

The \texttt{any\_ones} flag sends the 21-bit measurement word either to the decoding server over the packet stream, where bit 21 of the word selects the MWPM or the LUT decoder (Appendix~\ref{app:cpp-lut}), or to the embedded LUT decoder, which runs entirely in QUA and needs no round trip (Appendix~\ref{app:decoder}). The LUT decoder computes parities with integer arithmetic only: XOR is written as $a+b-2ab$ and mod-2 as $s-2\lfloor s/2\rfloor$. In both branches, a \texttt{ts\_pulse} whose amplitude encodes the decoded bit marks the moment the logical value becomes available (Fig.~\ref{fig:scope}).

\begin{lstlisting}[language=Python, basicstyle=\ttfamily\small, breaklines=true]
with if_(any_ones): # server decoder (MWPM or LUT)
    decode_packet.send()
    decode_packet.recv()
    assign(logical_vals[subcircuit],
           decode_packet.value & 1)
with else_(): # embedded LUT decoder
    assign(qua_w, decode_packet.value)
    # syndromes from data qubit parities
    assign(qua_sum_par, Cast.to_int((qua_w >> 14) & 1)+Cast.to_int((qua_w >> 17)&1))
    assign(qua_par1, qua_sum_par - 2*(qua_sum_par>>1))
    assign(qua_syndrome_idx, qua_par0 + 2*qua_par1 + 4*qua_par2 + 8*qua_par3)
    # LUT-based decoding
    assign(lut_val, lut_row_correct[qua_syndrome_idx])
    # row-based logical value
    assign(lut_correct_r0, lut_val & 1)
    assign(corrected_r0, qua_parity0 + lut_correct_r0 - 2*qua_parity0 * lut_correct_r0)
    # majority voting
    assign(qua_total_ones, corrected_r0 + corrected_r1 + corrected_r2)
    assign(logical_vals[subcircuit], qua_total_ones >> 1)
# play decoding-dependent logical outcome
play("ts_pulse" * amp(Cast.to_fixed(
         logical_vals[subcircuit])*0.75 + 0.25),"latency_marker")
\end{lstlisting}

\subsection{Packet Definitions}

The controller-decoder interface is declared once when defining the packets themselves. 
From these declarations, the packet-definition layer generates the matching QUA structs and C++ packet types used on the server.
We defined three packet classes: for the decoding, for requesting and sending pre-simulated data, and for the server to send the decoding latency report. 

\begin{lstlisting}[language=Python, basicstyle=\ttfamily\small, breaklines=true]

class DecodePacket:
    value: Scalar[int]  # QUA sends 21 bits + 1 bit for decoder choice
                    # server sends logical bit
class MeasurementBatchPacket:
    command: Scalar[int]  # 1=fill, 2=get, 0=done
    data:    Scalar[int]
class LatencyReportPacket:
    decode_ns:     Scalar[int]# Decode time
    turnaround_ns: Scalar[int]# recv-to-send time
\end{lstlisting}

\end{document}